\documentclass[12pt]{article}
\usepackage[utf8]{inputenc}

\usepackage[textwidth=7.25in,top=1.05in,bottom=1.1in]{geometry}
\usepackage[margin=0cm]{caption}

\title{\vspace{-2cm} Direct and Indirect Effects of Stochastic Interventions under Unmeasured Confounding}
\author{
Yang Bai\thanks{ National University of Singapore, Singapore, yang\_bai@u.nus.edu}, Baoluo Sun\thanks{ National University of Singapore, Singapore, stasb@nus.edu.sg}, Yifan Cui\thanks{Zhejiang University, China, cuiyf@zju.edu.cn}
}
\date{}

\usepackage{amsthm,amsmath,amssymb,bbm, bm}
\usepackage{natbib}
\usepackage{bibunits}
\usepackage{multirow}
\usepackage[pdftex]{graphicx}
\usepackage{wrapfig}
\usepackage{booktabs}

\usepackage{tikz}
\usetikzlibrary{shapes.geometric}
\usetikzlibrary{arrows.meta}
\usetikzlibrary{arrows}
\usetikzlibrary{shapes.multipart}
\usetikzlibrary{positioning, fit}
\tikzset{every picture/.append style={scale=0.8, transform shape}}

\usepackage{centernot}
\usepackage{array}
\usepackage{url}
\usepackage{algorithmic}
\usepackage[linesnumbered, ruled, vlined]{algorithm2e}
\usepackage{mathrsfs}
\usepackage{dsfont}
\usepackage{titling}
\usepackage{relsize}
\usepackage{rotating}
\usepackage{enumitem}
\usepackage{titling}
\usepackage{float}
\usepackage{subcaption}
\usepackage[colorlinks, linkcolor=blue, anchorcolor=blue, citecolor=blue]{hyperref}

\newtheorem{remark}{Remark}
\newtheorem{assumption}{Assumption}

\newtheorem{theorem}{Theorem}[section]
\newtheorem{lemma}{Lemma}[section] 
\newtheorem{proposition}{Proposition}[section]

\newtheorem{corollary}{Corollary}[section]

\newtheorem{example}{Example}

\makeatletter
\newcounter{algorithm}
\newcounter{breakablealgorithm}

\makeatother

\renewcommand{\baselinestretch}{1.58}
{\textwidth=6.5in}

\newcommand{\expit}{{\text{expit}}}

\newcommand{\supp}{{\rm{supp}}}

\newcommand{\cM}{{\mathcal{M}}}

\newcommand{\cH}{{\mathcal{H}}}
\newcommand{\cG}{{\mathcal{G}}}
\newcommand{\PP}{{\mathbbm{P}}}
\newcommand{\cO}{{\mathcal{O}}}
\newcommand{\cN}{{\mathcal{N}}}
\newcommand{\cQ}{{\mathcal{Q}}}
\newcommand{\cF}{{\mathcal{F}}}
\newcommand{\cI}{{\mathcal{I}}}

\newcommand{\indep}{\rotatebox[origin=c]{90}{$\models$}}
\newcommand{\E}{\mathbb{E}}

\begin{document}

\maketitle

\vspace{-1.5cm}

\begin{abstract}
    Stochastic interventions offer a flexible framework for evaluating changes in continuous treatment assignment, but unmeasured confounding complicates identifying their total, direct, and indirect effects. We develop proximal frameworks for population intervention effects and their mediation decompositions under stochastic treatment policies that may depend on the natural treatment and baseline covariates. This policy class includes deterministic modified treatment policies, randomized modifications, and uniform dose assignment targeting the average of the dose-response curve over a prespecified interval. Our frameworks accommodate unmeasured confounding of the treatment-outcome, treatment-mediator, and mediator-outcome relationships through observed confounding proxies. Under suitable identifying assumptions, we establish outcome regression, weighting, and doubly robust identification representations under bridge-existence conditions, without imposing completeness or uniqueness of bridge solutions. Furthermore, we derive influence functions and establish sufficient conditions for semiparametric efficiency. We construct cross-fitted proximal debiased machine learning estimators and establish joint $\sqrt{n}$-consistency and asymptotic normality for the total, direct, and indirect effects under projected product-rate conditions. These conditions can hold even when both bridge estimators converge at rates slower than $n^{-1/4}$. We develop regularized minimax bridge estimation and provide sufficient source conditions for the required convergence rates. We evaluate our estimators in simulations and illustrate their use with Job Corps data.
\end{abstract}

\noindent%

\section{Introduction}
\label{sec: introduction}

Evaluating a clinical or public health intervention often requires understanding both its overall effect and the pathways through which that effect operates \citep{robins1992identifiability}. For a continuous treatment such as a drug dose, the dose-response curve gives the mean outcome that would be observed if everyone were assigned a given dose \citep{kennedy2017non}, and average derivative effects summarize how outcomes respond to small shifts in treatment \citep{hines2026parameterizing}. A related policy question is how outcomes would change from those under usual care if doses were assigned within a clinically relevant range or if patients' usual doses were modified \citep{hubbard2008population}. Stochastic interventions formalize such changes in treatment assignment, and mediation analysis distinguishes the part of the policy effect operating through a mediator from other pathways \citep{diaz2012population,diaz2020causal}. When treatment, mediator, and outcome share unmeasured causes, adjustment for observed covariates alone may be insufficient to identify either the overall policy effect or its mediation components \citep{tchetgen2012semiparametric,ding2016sharp}.

A stochastic intervention specifies the distribution of the treatment an individual would receive under a hypothetical policy. \citet{diaz2012population} studied population intervention effects that compare the mean outcome under such a stochastic policy with the observed mean outcome. For binary treatments, an incremental propensity score intervention multiplies the conditional odds of treatment by a prespecified factor \citep{kennedy2019nonparametric}. For continuous treatments, exponential tilting of the treatment distribution conditional on baseline covariates can make higher or lower doses more likely \citep{schindl2026incremental}. A policy may also randomize whether or by how much to modify an individual's natural dose \citep{levis2024stochastic}. For example, it may reduce the dose by a fixed amount with a prespecified probability whenever the reduction is feasible, leaving the dose unchanged otherwise. Hence, two eligible individuals with the same natural dose and baseline covariates may receive different doses under a stochastic policy. When every feasible reduction is applied with probability one, the rule becomes a deterministic modified treatment policy, under which the natural dose and baseline covariates uniquely determine the assigned dose \citep{haneuse2013estimation,young2014identification}.

To unveil the mechanisms through which causal effects operate, mediation analysis distinguishes effects transmitted through a mediator from those operating through other pathways \citep{pearl2001direct, pearl2014interpretation}. Subsequent work has formalized mediation through edge and path interventions \citep{shpitser2016causal}, defined direct and indirect effects through interventions on mediator distributions \citep{vanderweele2014effect, vansteelandt2017interventional}, and developed treatment policies tailored to particular causal pathways \citep{nabi2018estimation, shpitser2018identification}. In defining the natural direct effect on the exposed, \cite{vansteelandt2012natural} compared exposure levels while holding each individual's mediator at its observed value. This use of the natural mediator as a reference also underlies the decomposition of the population intervention effect developed by \cite{diaz2020causal} for stochastic interventions on continuous treatments. The direct component captures the effect of changing treatment when the mediator is held at its natural value, while the indirect component captures the additional change in the outcome when the mediator responds to the assigned treatment. However, identifying these components requires suitable exchangeability conditions given observed covariates. Crucially, when treatment, mediator, and outcome share unmeasured causes, these conditions may fail, and identification then requires additional information.

Proximal causal inference \citep{miao2018identifying,cui2024semiparametric, tchetgen2024introduction} offers an approach to this challenge by using treatment-inducing and outcome-inducing proxies to identify causal effects under a variety of settings, including unmeasured categorical confounding \citep{shi2020multiply}, unmeasured effect modifiers \citep{su2026proximal}, and unmeasured treatment or outcome \citep{zhou2024causal,guo2026proximal}. In particular, \cite{cui2024semiparametric} developed semiparametric inference based on outcome and treatment confounding bridges, with related developments addressing longitudinal treatment effects \citep{ying2023proximal,tchetgen2024introduction}. For mediation analysis, \cite{dukes2023proximal} established proximal identification and inference for natural direct and indirect effects, while \cite{ghassami2025causal} considered settings in which the mediator itself is unobserved but proxy measurements are available. More recent work addresses population intervention indirect and intervening-variable effects \citep{bai2025proximal}, path-specific effects in the presence of unmeasured confounding \citep{bai2026proximal}, and mediation with hidden treatment-induced mediator-outcome confounders \citep{wu2026proximal}. 
For continuous treatments, \cite{cui2024semiparametric} noted that a treatment confounding bridge identifies the mean outcome if everyone were assigned a given dose, and \cite{wu2024doubly} developed a kernel-based doubly robust estimator of the resulting dose--response curve. In their policy evaluation example, \citet{kallus2026causal} identified the mean outcome when treatment is drawn from a distribution that depends on baseline covariates alone. \citet{olivas2025proximal} established identification of the mean outcome when the assigned dose is a deterministic modification of the individual's baseline covariates and natural dose. However, these results leave two unsolved questions under unmeasured confounding: how to evaluate a stochastic policy that uses both the natural dose and baseline covariates to randomize whether and by how much to modify that dose, and how to identify its direct and indirect effects through a mediator.

This paper makes three main contributions to the study of stochastic interventions on continuous treatments. First, we extend the stochastic intervention questions studied by \cite{young2019inverse} and \cite{hejazi2021efficient}, and the mediation decomposition of \cite{diaz2020causal} to settings in which unmeasured variables confound the treatment-outcome, treatment-mediator, and mediator-outcome relationships. Related approaches derive sensitivity bounds for stochastic policy effects \citep{levis2024stochastic} or identify effects of treatment changes induced by intervening on an instrument \citep{meixide2025causal}. In contrast, we point-identify the total, direct, and indirect effects of a stochastic policy specified directly on treatment. 
Second, we generalize proximal policy evaluation to stochastic policies that can randomize whether and by how much to modify an individual's natural dose given baseline covariates. Our identification formula for the policy mean recovers that of \citet{olivas2025proximal} for deterministic modified treatment policies and that of \citet{kallus2026causal} for treatment draws based on baseline covariates alone. Additionally, we extend both policy classes to mediation analysis by identifying the direct and indirect effects. 
Third, we connect interval averages of the dose-response curve to the mediation analysis under unmeasured confounding. Previous work has estimated the curve using adjustment for observed covariates \citep{kennedy2017non}, or additive instrumental variables \citep{chen2026double}. 
In addition, \cite{westling2020causal} estimate a monotone dose-response curve by first estimating its cumulative integral with respect to the marginal exposure distribution. 
When each individual's dose is drawn uniformly from the prespecified interval, the policy mean equals the average of the curve over that interval. Under our proxy assumptions, we jointly estimate the direct and indirect components of the difference between this interval average and the observed mean outcome, without first estimating the entire dose-response curve.

Specifically, in the presence of unmeasured confounding, we derive proximal outcome regression, weighting, and doubly robust representations to identify the total causal effect and its mediation components for stochastic interventions. Motivated by the bridge-existence approach of \cite{kallus2026causal}, our identification does not additionally require completeness or uniqueness of the observed bridge solutions. Furthermore, we derive efficient influence functions and develop cross-fitted proximal debiased machine learning estimators \citep{Chernozhukov2018}. We establish joint $\sqrt{n}$-consistency and asymptotic normality for the estimated total, direct, and indirect effects, together with local efficiency under suitable regularity conditions. Exploiting the conditional moment structure of the bridge equations, we establish projected product-rate conditions for these stochastic intervention effects under which valid $\sqrt{n}$-inference remains possible even when both bridge estimators converge more slowly than $n^{-1/4}$ in the ordinary $L_2$ norm. Building on minimax estimation for conditional moment models \citep{dikkala2020minimax, ghassami2022minimax}, we provide sufficient conditions under which our proposed regularized bridge estimators attain the rates required for valid $\sqrt{n}$-inference. Our analysis adapts the source condition arguments of \cite{meza2025nested} to proximal inference for stochastic interventions, accounting for the policy-transformed test functions that arise in treatment bridge estimation.
In simulations with unmeasured confounding, our estimators have smaller absolute bias, lower mean squared error, and confidence interval coverage closer to the nominal level than the estimator of \cite{diaz2020causal}. In the Job Corps study, our estimates suggest that stochastic extensions of first-year training significantly reduce fourth-year arrests partly through second-year employment.

\section{Causal estimands and identification}

\subsection{Stochastic interventions and causal effects}

In this section, we develop proximal identification strategies for the total, direct, and indirect effects of stochastic interventions in the presence of unmeasured confounding. Let $A$ denote a continuous or categorical treatment, $M$ a possibly multivariate mediator, $Y$ a continuous or discrete outcome, and $X$ a vector of observed baseline covariates. Let $U$ denote unmeasured confounders that may simultaneously affect $A$, $M$, and $Y$. We also observe a treatment-inducing confounding proxy $Z$ and an outcome-inducing confounding proxy $W$, subject to the proxy assumptions stated below. The observed data are $\cO=(A,M,Y,Z,W,X)$. We use $\PP$ for the full-data distribution, $\E$ for expectation under $\PP$, and $f(a|\cdot)$ for a conditional density or probability mass function of $A$.

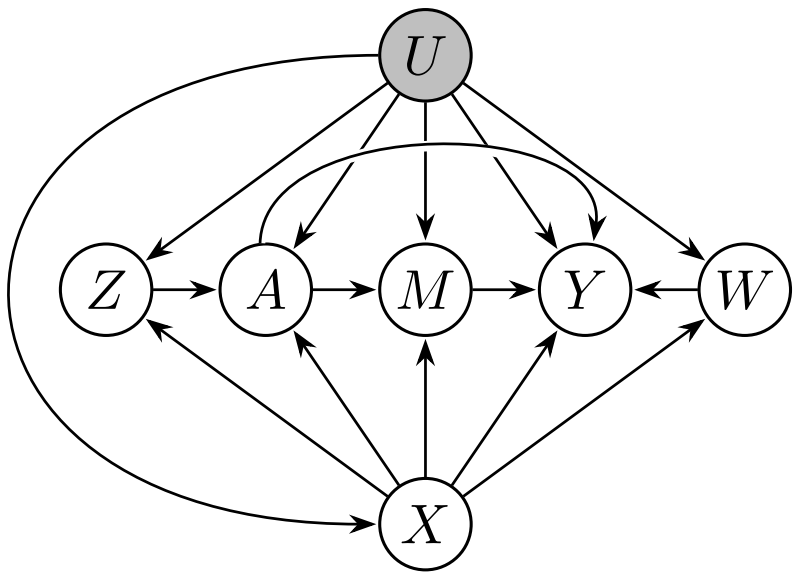
\begin{figure}[!ht]
    \renewcommand{\baselinestretch}{0.9}\selectfont\caption{{\footnotesize
        (a) Causal directed acyclic graph (DAG) under natural treatment assignment.
        (b) Single-world intervention graph (SWIG) for $Y(A_\delta)=Y(A_\delta,M(A_\delta))$, with the mediator responding to $A_\delta$.
        (c) SWIG for $Y(A_\delta, M)$, with $A_\delta$ applied to the $A\to Y$ edge, while the $A\to M\to Y$ path holds the mediator at its natural value $M=M(A)$. The bold circle and its dashed incoming arrows denote the stochastic intervention $A_\delta$ drawn from $K_\delta(\cdot\mid A, X)$. Shading denotes the unmeasured confounder $U$.}}
    \centering
    \resizebox{\linewidth}{!}{%
    \begin{tikzpicture}[
        x=1mm, y=0.85mm, font=\small,
        var/.style={circle,draw=black,text=black,minimum size=6.3mm,inner sep=.4mm},
        hidden/.style={var,fill=black!25},
        assigned/.style={var,line width=1.25pt},
        response/.style={ellipse,draw=black,text=black,inner xsep=.35mm,
                         inner ysep=.45mm,minimum height=6.3mm},
        arrow/.style={draw=black,-{Stealth[length=1.5mm,width=1.05mm]},
                      line width=.43pt,shorten >=.12mm},
        policy/.style={arrow,dash pattern=on 1.55pt off 1.1pt},
        overpass/.style={preaction={draw=white,line width=1.65pt,-}},
        letter/.style={font=\normalfont\small,inner sep=0pt},
        line width=.48pt
    ]
        \begin{scope}[shift={(0,-29)}]
            \node[hidden] (u) at (22,19) {$U$};
            \node[var] (x) at (22,-19) {$X$};
            \foreach \name/\pos/\value in {z/0/Z,a/11/A,m/22/M,y/33/Y,w/44/W}
                \node[var] (\name) at (\pos,0) {$\value$};
            \foreach \v in {z,a,m,y,w}{
                \draw[arrow] (u) -- (\v);
                \draw[arrow] (x) -- (\v);
            }
            \draw[arrow] (u.west) .. controls (-15,19) and (-15,-19) .. (x.west);
            \draw[arrow] (z) -- (a);
            \draw[arrow] (a) -- (m);
            \draw[arrow] (m) -- (y);
            \draw[arrow] (w) -- (y);
            \draw[arrow,overpass] (a.97) to[out=88,in=82] (y.80);
            \node[letter] at (21,-27) {(a) Causal DAG under natural law};
        \end{scope}

        \newcommand{\drawPolicyPanel}[5]{%
            \begin{scope}[shift={#1}]
                \node[hidden] (u) at (39,19) {$U$};
                \node[var] (x) at (23,-19) {$X$};
                \node[var] (z) at (0,0) {$Z$};
                \node[var] (a) at (10,0) {$A$};
                \node[assigned] (ad) at (23,0) {$A_\delta$};
                #2
                \node[response] (y) at (69.5,0) {$#3$};
                \node[var] (w) at (94,0) {$W$};

                \foreach \v in {a,m,y}{
                    \draw[arrow] (u) -- (\v);
                    \draw[arrow] (x) -- (\v);
                }
                \draw[arrow] (u.193) .. controls (24,16.3) and (2,12.5) .. (z.83);
                \draw[arrow] (x) -- (z);
                \draw[arrow] (u.5) .. controls (59,20.5) and (92,15) .. (w.94);
                \draw[arrow] (x.east) .. controls (51,-19.5) and (91,-21) .. (w.263);
                \draw[arrow] (u.167) .. controls (-18,23) and (-19,-20) .. (x.west);
                \draw[arrow] (z) -- (a);
                \draw[policy] (a) -- (ad);
                \draw[policy] (x) -- (ad);
                \draw[arrow,overpass] (ad.64) .. controls (30,12.8) and (65,13.5) .. (y.92);
                \draw[arrow] (m) -- (y);
                \draw[arrow] (w) -- (y);
                #4
                \node[letter] at (44,-27) {#5};
            \end{scope}%
        }

        \drawPolicyPanel{(67,0)}
            {\node[response] (m) at (39,0) {$M(A_\delta)$};}
            {Y(A_\delta,M(A_\delta))}
            {\draw[arrow] (ad) -- (m);}
            {(b) SWIG for the stochastic intervention}

        \drawPolicyPanel{(67,-58)}
            {\node[var] (m) at (39,0) {$M$};}
            {Y(A_\delta,M)}
            {\draw[arrow,overpass] (a.335) to[out=-33,in=-92] (m.south);}
            {(c) SWIG for the stochastic intervention on the $A\rightarrow Y$ pathway excluding $M$}
    \end{tikzpicture}%
    }
    \label{fig: stochastic diagrams}
\end{figure}

We formalize the relevant counterfactual variables using the following nonparametric structural equation model (NPSEM):
\begin{align}
    X = d_X(U,\epsilon_X),\quad Z = d_Z(U,X,\epsilon_Z),\quad &W = d_W(U,X,\epsilon_W), \notag \\
    A = d_A(Z,U,X,\epsilon_A),\quad M = d_M(A,U,X,\epsilon_M),\quad &Y = d_Y(A,M,W,U,X,\epsilon_Y).
  \label{eq-NPSEM}
\end{align}
Here, for each $V\in\{X, Z, W, A, M, Y\}$, $d_V$ is an unspecified deterministic function and $\epsilon_V$ is an exogenous error representing unobserved determinants of $V$ beyond the other variables included in its equation. Independence assumptions among exogenous errors $\left \{ \epsilon_X, \epsilon_Z, \epsilon_W, \epsilon_A, \epsilon_M, \epsilon_Y \right \}$ are implied in the stated identification assumptions below. Figure~\hyperref[fig: stochastic diagrams]{\ref*{fig: stochastic diagrams}(a)} depicts the causal ordering in NPSEM~\eqref{eq-NPSEM}. The unmeasured confounder $U$ can affect the baseline covariates $X$ as well as treatment $A$, mediator $M$, and outcome $Y$. The absence of $Z$ from the equations for $M$ and $Y$, and the absence of $W$ from the equations for $A$ and $M$, encode the structural exclusions associated with the proxy variables. The inclusion of $Z$ in $d_A$ and $W$ in $d_Y$ allows direct causal effects of $Z$ on $A$ and $W$ on $Y$, respectively, although such effects are not required by the stated proxy assumptions below.

We specify a stochastic intervention through a user-specified family of density or probability mass function $K_{\delta}(\cdot|A, X)$, referred to as the policy kernel, indexed by an intervention parameter $\delta$. Let $A_\delta$ represent a random draw from $K_{\delta}(\cdot|A, X)$, which specifies the conditional distribution of the intervention treatment $A_{\delta}$ given the natural treatment $A$ and baseline covariates $X$, and may depend on the observed-data distribution $f(a|X)$. Figures~\hyperref[fig: stochastic diagrams]{\ref*{fig: stochastic diagrams}(b)} and \hyperref[fig: stochastic diagrams]{\ref*{fig: stochastic diagrams}(c)} show how the policy uses the natural treatment $A$ and baseline covariates $X$ to generate $A_{\delta}$. When the policy kernel $K_{\delta}(\cdot|A, X)$ depends on $A$, the assigned treatment can remain associated with $U$ given $X$.

Under the stochastic intervention, $A_{\delta}$ replaces $A$ in the downstream structural equations in NPSEM~\eqref{eq-NPSEM}, while exogenous variables remain unchanged. The counterfactual mediator and outcome are therefore
{\small
\begin{gather*}
    M(A_\delta)=d_M(A_\delta,U,X,\epsilon_M), \qquad
    Y(A_\delta,M)=d_Y(A_\delta,M,W,U,X,\epsilon_Y), \\
    Y(A_\delta)=Y(A_\delta,M(A_\delta))
    =d_Y(A_\delta,M(A_\delta),W,U,X,\epsilon_Y).
\end{gather*}}

Remark~\ref{Remark: deterministic intervention} clarifies that the deterministic intervention fixing $A=a$ is a special case of the stochastic interventions considered here \citep{pearl2009causality, diaz2012population}.

{\small
\begin{remark}[Deterministic interventions]
    The deterministic intervention assigning a fixed treatment level $A=a$ is obtained by setting $K_{\delta}$ to a point mass at $a$, so $A_{\delta}=a$ almost surely. The corresponding counterfactual mediator is $M(a)=d_M(a,U,X,\epsilon_M)$. Let $Y(a,m)$ denote the potential outcome that would be observed if treatment $A$ and mediator $M$ were set to $A=a$ and $M=m$, respectively. Under NPSEM~\eqref{eq-NPSEM}, $Y(a,m)=d_Y(a,m,W,U,X,\epsilon_Y)$, and we write $Y(a)=Y(a,M(a))$. 
    For a continuous treatment, the causal dose-response curve maps each dose $a$ to the mean potential outcome $\E[Y(a)]$ that would be observed if everyone were assigned that dose \citep{kennedy2017non}.
  \label{Remark: deterministic intervention}
\end{remark}}

Depending on the choice of $K_{\delta}$, the intervention may modify the natural treatment uniquely determined by itself and baseline covariates, or draw a new treatment value from a distribution depending only on baseline covariates. We illustrate these two constructions through modified treatment policies and exponential tilting in the following Examples~\ref{example: MTP} and \ref{example: exponential tilting}.

{\small
\begin{example}[Modified treatment policies]
    As a special case of the general stochastic intervention, the modified treatment policy (MTP) \citep{haneuse2013estimation, olivas2025proximal} sets $A_{\delta}=d_{\delta}(A, X)$ uniquely determined by an explicit function of the natural treatment and baseline covariates, so that $K_{\delta}(\cdot|A, X)$ degenerates to a point mass at $d_{\delta}(A, X)$ with probability one. For example, suppose that $A$ is continuous and its conditional distribution given $X=x$ has support $(l(x),u(x))$, and consider the shift policy: \begin{equation}
        d_{\delta}(a,x)=
        \begin{cases}
            a-\delta, & \text{if } a>l(x)+\delta, \\
            a, & \text{if } a\leq l(x)+\delta,
        \end{cases}
      \label{eq: shift policy}
    \end{equation}
    where $\delta>0$ is a user-specified reduction in treatment. This policy reduces treatment by $\delta$ when the resulting value exceeds the lower support bound and otherwise leaves treatment unchanged.
  \label{example: MTP}
\end{example}}

{\small
\begin{example}[Exponential tilting]
    Consider the special case in which the policy kernel depends on the baseline covariates alone \citep{kallus2026causal}, so that $K_{\delta}(\cdot|A, X)=K_{\delta}(\cdot|X)$, which implies $A_{\delta}\indep A\mid X$. Following \cite{diaz2020causal}, one choice for policy kernel of $A_{\delta}$ is the exponential tilting:
    \begin{equation}
        K_{\delta}(a|x)=\frac{\exp(\delta a)f(a|x)}{c_{\delta}(x)},\qquad c_{\delta}(x)=\int\exp(\delta a)f(a|x)\mathrm{d}a,
      \label{eq: exponential tilting}
    \end{equation}
    where $\delta\in\mathbb{R}$ satisfies $0<c_{\delta}(X)<\infty$ almost surely. 
    Theorem~\ref{thm-id} identifies the effects of this tilt, and the inference using Theorem~\ref{thm-EIF} applies when the reference treatment distribution is held fixed across submodels.
  \label{example: exponential tilting}
\end{example}}

We now define the causal effects of interest under the stochastic intervention $A_{\delta}$. The population intervention effect (PIE) compares the expected outcome under the intervention with that under the naturally observed treatment, extending the population intervention contrast of \cite{hubbard2008population} to stochastic interventions. Its interpretation depends on the specified policy $K_{\delta}$. For example, under the shift policy in Example~\ref{example: MTP}, the PIE measures the mean outcome change from reducing treatment by $\delta$ whenever the specified reduction is feasible.
To distinguish the direct and indirect components of this effect, we consider the counterfactual means
\begin{equation}
    \psi(\delta) = \E\left [ Y(A_{\delta},M(A_{\delta})) \right ], \qquad \theta(\delta) = \E\left [ Y(A_{\delta},M) \right ].
  \label{eq: targets}
\end{equation}
The use of the natural mediator in $\theta(\delta)$ parallels \citet{vansteelandt2012natural}, who studied $\E[Y(a^\ast,M)\mid A=a]$ among individuals with observed exposure $a$. Here, the stochastic policy assigns treatment, and the mean is taken over the target population.
In particular, $\psi(\delta)$ corresponds to Figure~\hyperref[fig: stochastic diagrams]{\ref*{fig: stochastic diagrams}(b)} where $A_{\delta}$ intervenes in both the mediator and outcome, whereas $\theta(\delta)$ corresponds to Figure~\hyperref[fig: stochastic diagrams]{\ref*{fig: stochastic diagrams}(c)} in which the outcome receives the same policy treatment but the mediator retains its natural value $M=M(A)$. Writing $\mu=\E(Y)$, we follow \cite{diaz2020causal} in defining the PIE, population intervention indirect effect (PIIE), and population intervention direct effect (PIDE) as
\begin{align}
    PIE(\delta) &= \psi(\delta)-\mu = \E\left[ Y(A_\delta) - Y \right], \notag \\
    PIIE(\delta) &= \psi(\delta)-\theta(\delta) = \E\left [ Y(A_{\delta},M(A_{\delta}))-Y(A_{\delta},M) \right ], \notag \\
    PIDE(\delta) &= \theta(\delta)-\mu = \E\left [ Y(A_{\delta},M)-Y(A,M) \right ].
  \label{eq: effects}
\end{align}
Thus, $PIE(\delta)=PIIE(\delta)+PIDE(\delta)$. The PIIE compares Figure~\hyperref[fig: stochastic diagrams]{\ref*{fig: stochastic diagrams}(b)} with Figure~\hyperref[fig: stochastic diagrams]{\ref*{fig: stochastic diagrams}(c)}, measuring the effect of changing the mediator from $M$ to $M(A_{\delta})$, with treatment held at $A_{\delta}$ in both counterfactual outcomes. The PIDE compares Figure~\hyperref[fig: stochastic diagrams]{\ref*{fig: stochastic diagrams}(c)} with Figure~\hyperref[fig: stochastic diagrams]{\ref*{fig: stochastic diagrams}(a)}, measuring the effect of changing treatment from $A$ to $A_{\delta}$ while retaining the natural mediator. Since $\mu$ can be estimated directly by the empirical mean of $Y$, identification and estimation of these effects reduce to those of $\psi(\delta)$ and $\theta(\delta)$.

{\small
\begin{remark}[Interval averages of the dose-response curve]
   Suppose that a stochastic policy draws each individual's dose uniformly from the interval $[\ell,r]$, so that $K_\delta(\cdot\mid A, X)=\operatorname{Unif}[\ell,r]$. By independent policy randomization, $\psi(\delta) = \frac{1}{r-\ell}\int_\ell^r \E[Y(a)]\,\mathrm{d}a$ and $\theta(\delta) = \frac{1}{r-\ell}\int_\ell^r \E[Y(a,M)]\,\mathrm{d}a$. Thus, $\psi(\delta)$ is the interval average of the dose-response curve, and $\theta(\delta)$ is the corresponding average when each individual's mediator is held at its natural value. Relative to the observed mean $\mu=\E(Y)$, the total effect of uniform dose assignment is $\psi(\delta)-\mu$. Its indirect component, $\psi(\delta)-\theta(\delta)$, averages $\E[Y(a,M(a))-Y(a,M)]$ over the interval. Its direct component, $\theta(\delta)-\mu$, averages $\E[Y(a,M)-Y]$ over the same interval.
 \label{rem: interval dose response}
\end{remark}}

\subsection{Identification}

We state the identification for $\psi(\delta)$ and $\theta(\delta)$ in parallel, using common notation to present their shared arguments. For a fixed $\delta$, let $j\in\{\psi,\theta\}$ and define
\begin{equation}
    C_{\psi}=X,\quad C_{\theta}=(M,X),\qquad \eta_{\psi}=\psi(\delta),\quad \eta_{\theta}=\theta(\delta).
  \label{eq: common notation}
\end{equation}
For $V=U$ or $W$, let $g_{j,\delta}(a|V,C_j)$ denote the induced conditional density or probability mass function of $A_{\delta}$ given $V,C_j$. Under the independent randomization used to generate $A_{\delta}$, its conditional law is obtained by averaging the policy kernel $K_\delta$ over the conditional distribution of the natural treatment given $V, C_j$ as follows:
\begin{equation}
    g_{j,\delta}(a|v,c_j) = \int K_{\delta}(a|a_0,x)f(a_0|v,c_j)\mathrm{d}a_0.
  \label{eq: induced distribution}
\end{equation}

\begin{assumption}[Consistency and latent mean exchangeability]
   Suppose that $M=M(A)$ and $Y=Y(A,M)=Y(A)$ almost surely. For identification of $\psi(\delta)$, assume that 
   $$\E\!\left[Y(a)\mid A=a_0,U=u,X=x\right] = \E\!\left[Y(a)\mid U=u,X=x\right]$$
   for almost every $(u,x)\in \operatorname{supp}(U,X)$ and all $a,a_0\in\operatorname{supp}(A\mid U=u,X=x)$.
   
   For identification of $\theta(\delta)$, assume that
   $$\E\!\left[Y(a,m)\mid A=a_0,M=m,U=u,X=x\right] = \E\!\left[Y(a,m)\mid M=m,U=u,X=x\right]$$
   for almost every $(m,u,x)\in \operatorname{supp}(M,U,X)$ and all $a,a_0\in\operatorname{supp}(A\mid M=m,U=u,X=x)$.
 \label{asm: exchangeability}
\end{assumption}

Assumption~\ref{asm: exchangeability} first requires consistency, which links the observed mediator and outcome to their counterfactual values under the treatment actually received. For $\psi(\delta)$, latent mean exchangeability requires that, among individuals with the same $U$ and $X$, the mean outcome under a given dose $a$ be the same across groups defined by their natural dose $a_0$. For $\theta(\delta)$, the same comparison is made among individuals who also share the same natural mediator value $M=m$, with the mediator held at $m$ when evaluating the mean outcome under dose $a$. Notably, Assumption~\ref{asm: exchangeability} relaxes the assumption in \cite{diaz2020causal} by conditioning on $U$, allowing the treatment-outcome, treatment-mediator, and mediator-outcome relationships to remain confounded even after adjusting for $X$ alone.

\begin{assumption}[Conditional absolute continuity]
    For each $j\in\{\psi,\theta\}$ and almost every $(u,c_j)$ under the law of $(U,C_j)$, the conditional law of $A_{\delta}$ given $(U,C_j)=(u,c_j)$ is absolutely continuous with respect to the conditional law of $A$ given the same stratum. That is,
    $$
        \PP(A\in B\mid U=u,C_j=c_j)=0\quad\Longrightarrow\quad \PP(A_{\delta}\in B\mid U=u,C_j=c_j)=0.
        $$
    for every measurable set of treatment values $B$.
  \label{asm: support}
\end{assumption}

Assumption~\ref{asm: support} requires that every treatment set receiving positive probability under the stochastic intervention also receives positive probability under the natural treatment law in the same stratum. For $\psi(\delta)$, the comparison is within strata of $U, X$, and for $\theta(\delta)$, it is within strata of $M, U, X$. The comparison concerns the law induced by the $\delta$-specific intervention of interest within each stratum. For example, if the natural dose has a positive density on the real line within each stratum, shifting each dose by a fixed amount preserves absolute continuity.

\begin{assumption}[Proxy variables]
    For each $j\in\{\psi,\theta\}$, (i) $Y\indep Z\mid A,U,C_j$; (ii) $W\indep (A,Z)\mid U,C_j$.
  \label{asm: proxies}
\end{assumption}

Assumption~\ref{asm: proxies} specifies the conditional independence restrictions on the treatment-inducing proxy $Z$ and outcome-inducing proxy $W$. For $j\in\{\psi,\theta\}$, condition (i) requires that $Z$ provide no additional information about $Y$ conditional on $A, U, C_j$, whereas condition (ii) requires that $W$ be independent of the pair $(A, Z)$ conditional on $U, C_j$. Additionally, Assumption~\ref{asm: proxies} essentially implies the absence of direct arrows between $Z$ and $M$, or between $W$ and $M$ in the DAG. Figure~\hyperref[fig: stochastic diagrams]{\ref*{fig: stochastic diagrams}(a)} illustrates one causal structure compatible with Assumption~\ref{asm: proxies}; however, Assumption~\ref{asm: proxies} does not necessarily require $Z$ to cause $A$ or $W$ to cause $Y$. 

For $j\in\{\psi,\theta\}$, we define observed outcome and treatment confounding bridges as square-integrable functions $h_j(W, A, C_j)$ and $q_j(Z, A, C_j)$ satisfying, respectively,
\begin{align}
    \E\left [ Y-h_j(W,A,C_j)\mid Z,A,C_j \right ] &= 0, \label{eq: observed outcome bridge} \\
    \E\left [ q_j(Z,A,C_j)\mid W,A,C_j \right ] &= \frac{g_{j,\delta}(A|W,C_j)}{f(A|W,C_j)}. \label{eq: observed treatment bridge}
\end{align}
Thus, the bridges for $\psi(\delta)$ are functions of $(W,A,X)$ and $(Z,A,X)$, whereas their mediation counterparts for $\theta(\delta)$ additionally depend on $M$. Note that the outcome bridges $h_\psi$ and $h_\theta$ do not depend on $\delta$. In contrast, the treatment bridges $q_\psi$ and $q_\theta$ depend on $\delta$, which is suppressed in the notation.

The observed bridge equations~\eqref{eq: observed outcome bridge} and \eqref{eq: observed treatment bridge} involve only the observed-data distribution. The existence of solutions to these equations does not, by itself, guarantee identification of the counterfactual means. To connect these solutions to the latent confounding structure, we require a latent bridge of one type together with an observed bridge of the other type.

\begin{assumption}[Bridge existence]
    For each $j\in\{\psi,\theta\}$, at least one of the following conditions holds:
    \leavevmode \\
    \hspace*{1em} (i) There exist square-integrable functions $h_j^{\circ}$ and $q_j$, where $q_j$ satisfies \eqref{eq: observed treatment bridge} and $h_j^{\circ}$ is a latent outcome confounding bridge satisfying
    \begin{equation}
        \E\left [ h_j^{\circ}(W,A,C_j)\mid A,U,C_j \right ]=\E(Y\mid A,U,C_j).
      \label{eq: latent outcome bridge}
    \end{equation}
    \hspace*{1em} (ii) There exist square-integrable functions $q_j^{\circ}$ and $h_j$, where $h_j$ satisfies \eqref{eq: observed outcome bridge} and $q_j^{\circ}$ is a latent treatment confounding bridge satisfying
    \begin{equation}
        \E\left [ q_j^{\circ}(Z,A,C_j)\mid A,U,C_j \right ]=\frac{g_{j,\delta}(A|U,C_j)}{f(A|U,C_j)}.
      \label{eq: latent treatment bridge}
    \end{equation}
  \label{asm: bridges}
\end{assumption}

\vspace{-1cm}
The superscript $\circ$ indicates that a bridge satisfies an equation involving the unobserved confounders $U$. Assumption~\ref{asm: bridges} formulates identification directly through the existence of bridges, without imposing completeness or uniqueness conditions. In particular, this approach avoids additional completeness restrictions \citep{miao2018identifying, cui2024semiparametric, tchetgen2024introduction} involving $U$, which cannot generally be verified from the observed data alone. The existence of a latent bridge nevertheless remains a restriction on the unobserved-data distribution. The following lemma connects the latent and observed bridge equations.

\begin{lemma}[Latent and observed confounding bridges]
    Under Assumptions~\ref{asm: support} and \ref{asm: proxies}, the following statements hold for each $j\in\{\psi,\theta\}$:
    \leavevmode \\
    \hspace*{1em} (i) Any square-integrable latent outcome confounding bridge $h_j^{\circ}$ satisfying \eqref{eq: latent outcome bridge} also solves the observed outcome bridge equation \eqref{eq: observed outcome bridge}.
    \leavevmode \\
    \hspace*{1em} (ii) Any square-integrable latent treatment confounding bridge $q_j^{\circ}$ satisfying \eqref{eq: latent treatment bridge} also solves the observed treatment bridge equation \eqref{eq: observed treatment bridge}.
  \label{lem: latent observed bridges}
\end{lemma}

Lemma~\ref{lem: latent observed bridges} implies that either part of Assumption~\ref{asm: bridges} guarantees the existence of both observed bridges. Their solutions need not be unique, and the applicable alternative, Condition~(i) or (ii) in Assumption~\ref{asm: bridges}, may differ between $\psi(\delta)$ and $\theta(\delta)$.

To express the identification results in a common form, define the policy averaging operator $\mathcal K_{\delta}$ and the doubly robust score $\phi_{j,\delta}$ by
\begin{align}
    \mathcal K_{\delta}h_j(\cO) &= \int h_j(W,a,C_j)K_{\delta}(a|A,X) \mathrm{d}a, \label{eq: policy operator} \\
    \phi_{j,\delta}(\cO;h_j,q_j) &= \mathcal K_{\delta}h_j(\cO)+q_j(Z,A,C_j)\left [ Y-h_j(W,A,C_j) \right ]. \label{eq: score}
\end{align}
Under the mechanism that generates $A_{\delta}$, it follows that $\mathcal K_{\delta}h_j(\cO)=\E[h_j(W, A_{\delta}, C_j)\mid\cO]$. Thus, the operator $\mathcal K_{\delta}$ averages the outcome bridge over the intervention distribution while retaining the observed values of $W$ and $C_j$. The score $\phi_j$ augments this average with a residual correction weighted by the treatment bridge.

The following lemma characterizes the bias of the augmented representation, $\E\left [ \phi_{j,\delta}(\cO;h_j^{\dagger},q_j^{\dagger}) \right ]$, through a product of errors in the two bridge functions.

\begin{lemma}[Exact bias identity]
    For each $j\in\{\psi,\theta\}$, let $h_j$ and $q_j$ be observed outcome and treatment confounding bridges satisfying \eqref{eq: observed outcome bridge} and \eqref{eq: observed treatment bridge}, respectively. For arbitrary square-integrable candidate functions $h_j^{\dagger}$ and $q_j^{\dagger}$,
    {\small \begin{align}
        &\E\left [ \phi_{j,\delta}(\cO;h_j,q_j) - \phi_{j,\delta}(\cO;h_j^{\dagger}, q_j^{\dagger}) \right ]
        = \E\left \{ \left [ h_j(W,A,C_j) - h_j^{\dagger}(W,A,C_j) \right ] \left [ q_j(Z,A,C_j) - q_j^{\dagger}(Z,A,C_j) \right ] \right \}.
      \label{eq: exact bias}
    \end{align}}
  \label{lem: exact bias}
\end{lemma}

\vspace{-1cm}
Theorem~\ref{thm-id} establishes identification of $\psi(\delta)$ and $\theta(\delta)$ under the preceding assumptions. Based on the bias result in Lemma~\ref{lem: exact bias}, Theorem~\ref{thm-id} also establishes the double robustness of \eqref{eq: score}: its expectation equals $\eta_j$ when either candidate bridge function satisfies its corresponding observed bridge equation.

\begin{theorem}[Identification and double robustness]
    Under Assumptions~\ref{asm: exchangeability}--\ref{asm: bridges}, $\eta_j$ is identified for each $j\in\{\psi,\theta\}$. Specifically, let $h_j$ and $q_j$ be any observed outcome and treatment confounding bridges satisfying \eqref{eq: observed outcome bridge} and \eqref{eq: observed treatment bridge}, respectively. Then,
    \begin{align}
        \eta_j &= \E\left [ \mathcal K_{\delta}h_j(\cO) \right ]=\E\left [ Yq_j(Z,A,C_j) \right ] \notag \\
        &= \E\left [ \phi_{j,\delta}(\cO;h_j^{\dagger},q_j^{\dagger}) \right ],
      \label{eq: identification}
    \end{align}
    where $h_j^{\dagger}$ and $q_j^{\dagger}$ are square-integrable candidate functions such that either $h_j^{\dagger}$ is the observed outcome bridge satisfying \eqref{eq: observed outcome bridge} or $q_j^{\dagger}$ is the observed treatment bridge satisfying \eqref{eq: observed treatment bridge}, or both.
  \label{thm-id}
\end{theorem}

Theorem~\ref{thm-id} provides three proximal identification formulas for each counterfactual mean $\psi(\delta)$ and $\theta(\delta)$: proximal outcome regression (POR), proximal weighting (PW), and proximal doubly robust (PDR) representations. For example, the mediation POR representation is $\theta(\delta)=\E[\mathcal K_{\delta}h_\theta(\cO)]$. Although the bridge functions need not be unique, all admissible solutions yield the same value of the corresponding target. All proofs are provided in the Supplementary Material.

The result for $\psi(\delta)$ in Theorem~\ref{thm-id} specializes to proximal identification under modified treatment policies \citep{olivas2025proximal} when $K_{\delta}(\cdot|A,X)$ is a point mass at $d_{\delta}(A,X)$, so that $A_{\delta}=d_{\delta}(A,X)$. We examine this special case in Section~\ref{sec: connection to MTP}.

{\small
\begin{remark}[Stochastic policies that depend on the treatment-inducing proxy]
   For a policy that additionally depends on $Z$, which draws $A_\delta$ from $K_\delta(\cdot\mid A, X, Z)$, Theorem~\ref{thm-id} still holds with the policy operator and the treatment bridge density ratios evaluated under $K_\delta(\cdot\mid A, X, Z)$, by additionally assuming that the conditional absolute continuity in Assumption~\ref{asm: support} also holds within almost every stratum of $(Z, U, C_j)$, and strengthening the latent mean exchangeability in Assumption~\ref{asm: exchangeability} as follows. For identification of $\psi(\delta)$, assume that 
   $$\E[Y(a)\mid A=a_0,Z=z,U=u,X=x] = \E[Y(a)\mid U=u,X=x]$$ 
   for almost each $(z,u,x)\in \operatorname{supp}(Z,U,X)$ and all $a,a_0\in\operatorname{supp}(A\mid Z=z,U=u,X=x)$.

   For identification of $\theta(\delta)$, assume that
   $$ \E[Y(a,m)\mid A=a_0,Z=z,M=m,U=u,X=x] = \E[Y(a,m)\mid M=m,U=u,X=x]$$
   for almost each $(z,m,u,x)\in \operatorname{supp}(Z,M,U,X)$ and all $a,a_0\in\operatorname{supp}(A\mid Z=z,M=m,U=u,X=x)$.
\end{remark}}

\subsection{Connection with modified treatment policies}
\label{sec: connection to MTP}

We relate Theorem~\ref{thm-id} to proximal MTP identification in \cite{olivas2025proximal}. Suppose that $K_{\delta}(\cdot|A,X)$ degenerates to a point mass at $d_{\delta}(A,X)$ with probability one, so that $A_{\delta}$ becomes a deterministic modification of $A, X$ as $A_{\delta}=d_{\delta}(A,X)$. The policy average operator in \eqref{eq: policy operator} then becomes 
\begin{equation}
    \mathcal K_{\delta}h_j(\cO)=h_j(W,d_{\delta}(A,X),C_j).
  \label{eq: MTP outcome bridge score}
\end{equation}
In particular, for $j=\psi$, the doubly robust score reduces to
\begin{align}
    \phi_{\psi,\delta}(\cO;h_\psi,q_\psi)
    = h_\psi(W,d_{\delta}(A,X),X) + q_\psi(Z,A,X)\left [ Y-h_\psi(W,A,X) \right ].
  \label{eq: MTP score}
\end{align}
For continuous treatment, suppose additionally that, for each $x$, $d_{\delta}(\cdot,x)$ is strictly increasing and continuously differentiable with positive derivative. The induced conditional density is then
\begin{equation}
    g_{j,\delta}(a|v,c_j)=I\left\{a\in d_{\delta}(\supp(A|v,c_j),x)\right\} \left| \frac{\partial d_{\delta}^{-1}(a,x)}{\partial a} \right| f(d_{\delta}^{-1}(a,x)|v,c_j).
  \label{eq: MTP density}
\end{equation}
For $j=\psi$, substituting \eqref{eq: MTP density} with $V=W$ and $V=U$ into \eqref{eq: observed treatment bridge} and \eqref{eq: latent treatment bridge}, respectively, yields the observed and latent treatment confounding bridge equations for MTPs. Together with \eqref{eq: MTP outcome bridge score} and \eqref{eq: MTP score}, these results recover the proximal MTP identification formulas for $\E[Y(d_{\delta}(A, X))]$ of \cite{olivas2025proximal} under our identification assumptions.

Our framework extends the MTP intervention to stochastic interventions and additionally identifies the mediation mean $\theta(\delta)$, allowing the total intervention effect to be decomposed into PIIE and PIDE. For an MTP, this additional target is $\theta(\delta)=\E[Y(d_{\delta}(A, X), M)]$, which retains the natural mediator and is not considered in \cite{olivas2025proximal}. Furthermore, the stochastic intervention formulation also accommodates noninvertible policies subject to the stated support and bridge conditions.

\section{Estimation and inference}
\label{sec: inference}

In this section, we develop estimators of $\psi(\delta)$ and $\theta(\delta)$ based on their influence functions and establish joint inference for the total, direct, and indirect effects. Recall that $\eta_j$ denotes $\psi(\delta)$ when $j=\psi$ and $\theta(\delta)$ when $j=\theta$. Throughout this section, the intervention parameter $\delta$ and policy kernel $K_{\delta}$ are user-specified and held fixed along statistical submodels.

\subsection{Influence functions and local efficiency}

For joint inference on $\psi(\delta)$ and $\theta(\delta)$, let $\cM_{sp}$ denote the model of observed-data distributions under each of which, for every $j\in\{\psi,\theta\}$, the observed outcome bridge equation~\eqref{eq: observed outcome bridge} admits a square-integrable solution $h_j$. Apart from these requirements, $\cM_{sp}$ imposes no further restrictions on the observed-data distribution.
Fix a choice $P\mapsto h_{j,P}$ of an observed outcome bridge and define $\eta_j(P)=\E_P[\mathcal K_\delta h_{j,P}(\cO)]$ along the regular submodels considered below. The stated moment and differentiability conditions apply to this choice. At the true law $P_0$, the existence of an observed treatment bridge ensures that $\eta_j(P_0)$ is invariant to the choice of outcome bridge. 

For each $j\in\{\psi,\theta\}$, define the conditional expectation operator $T_j:L_2(W,A,C_j) \rightarrow L_2(Z,A,C_j)$ and its adjoint $T_j^*:L_2(Z,A,C_j)\rightarrow L_2(W,A,C_j)$ by
\begin{equation}
    T_j b=\E\left [ b(W,A,C_j)\mid Z,A,C_j \right ],\qquad T_j^* s=\E\left [ s(Z,A,C_j)\mid W,A,C_j \right ].
  \label{eq: conditional operators}
\end{equation}
In particular, the adjoint relation between $T_j$ and $T_j^*$ follows from $\E[(T_jb)s]=\E[b(T_j^*s)]=\E(bs)$. The $L_2$ spaces and their inner products are defined under the true observed-data law. In this notation, the observed bridge equations~\eqref{eq: observed outcome bridge} and \eqref{eq: observed treatment bridge} become
\begin{equation*}
    T_j h_j = \E(Y\mid Z,A,C_j), \qquad T_j^*q_j=r_{j,\delta},
\end{equation*}
where $r_{j,\delta}=g_{j,\delta}(A|W,C_j)/f(A|W,C_j)$.

To derive the influence functions, assume that, along every regular dominated submodel of $\cM_{sp}$ through the true law, the selected outcome bridge solutions admit differentiable paths in $L_2$, and differentiation may be interchanged with the expectations and policy integrals. At the true law, assume $\E(Y^2)<\infty$ and that the displayed influence functions are square-integrable. These analytic conditions justify differentiating the observed bridge equations. The following Assumption~\ref{asm: regularity} states a separate sufficient condition for local efficiency.

\begin{assumption}[Operator regularity]
    For $j\in\{\psi,\theta\}$, $T_j$ and $T_j^*$ are surjective at the true observed-data law.
  \label{asm: regularity}
\end{assumption}

Surjectivity means that every function in the codomain can be expressed as the conditional expectation of a function in the domain. Requiring both adjoint operators to be surjective also implies that they are one-to-one and have bounded inverses. Thus, Assumption~\ref{asm: regularity} implies uniqueness of the observed bridges and imposes stronger restrictions than those used for causal identification in Theorem~\ref{thm-id}. Importantly, Assumption~\ref{asm: regularity} is imposed only for the local efficiency conclusions below.

\begin{theorem}[Influence functions and local efficiency]
    Suppose that the identification conditions of Theorem~\ref{thm-id} and the differentiability and moment conditions stated above hold, and the observed treatment bridge equation~\eqref{eq: observed treatment bridge} admits a square-integrable solution $q_j$ at the true observed-data law. Then, an influence function for estimating $\eta_j$ under model $\cM_{sp}$ satisfying \eqref{eq: observed outcome bridge}, for each $j\in\{\psi,\theta\}$, is
    \begin{align}
        D_{j,\delta}(\cO) &= \phi_{j,\delta}(\cO;h_j,q_j)-\eta_j \notag \\
        &= \mathcal K_{\delta}h_j(\cO)+q_j(Z,A,C_j)\left [ Y-h_j(W,A,C_j) \right ]-\eta_j.
      \label{eq: IF}
    \end{align}
    Furthermore, if Assumption~\ref{asm: regularity} also holds, $D_{j,\delta}$ is the efficient influence function for estimating $\eta_j$ in the model $\cM_{sp}$. The corresponding efficiency bound is $\E[D_{j,\delta}^2(\cO)]$.
  \label{thm-EIF}
\end{theorem}

The influence function consists of the policy average of the outcome bridge and a correction obtained by weighting its residual with the treatment bridge. Both components are needed to account for variation in the observed-data distribution. Under Assumption~\ref{asm: regularity}, the bridge equations remain solvable under sufficiently small bounded perturbations of that distribution, so they do not restrict the tangent space locally. Consequently, the variance in Theorem~\ref{thm-EIF} is the lower bound for regular asymptotically linear estimation. Assumption~\ref{asm: regularity} ensures that $T_j$ and $T_j^*$ are bounded bijections with bounded inverses, and hence the observed outcome and treatment bridge solutions are unique. Without Assumption~\ref{asm: regularity}, \eqref{eq: IF} remains an influence function, but its variance is not asserted to be the efficiency bound. 

Since $PIE(\delta)$, $PIIE(\delta)$, and $PIDE(\delta)$ are linear contrasts of $\psi(\delta)$, $\theta(\delta)$, and $\mu$, Theorem~\ref{thm-EIF} yields the following corollary.

\begin{corollary}[Influence functions for the causal effects]
    Under the conditions of Theorem~\ref{thm-EIF}, let $D_{\mu}(\cO)=Y-\mu$. Influence functions for $PIE(\delta)$, $PIIE(\delta)$, and $PIDE(\delta)$ are, respectively,
    \begin{align}
        D_{PIE,\delta}(\cO) &= D_{\psi,\delta}(\cO)-D_{\mu}(\cO), \notag \\
        D_{PIIE,\delta}(\cO) &= D_{\psi,\delta}(\cO)-D_{\theta,\delta}(\cO), \notag \\
        D_{PIDE,\delta}(\cO) &= D_{\theta,\delta}(\cO)-D_{\mu}(\cO).
      \label{eq: effect IF}
    \end{align}
    Furthermore, if Assumption~\ref{asm: regularity} also holds, these are the corresponding efficient influence functions in $\cM_{sp}$, with efficiency bounds $\E[D_{PIE,\delta}^2(\cO)]$, $\E[D_{PIIE,\delta}^2(\cO)]$, and $\E[D_{PIDE,\delta}^2(\cO)]$, respectively.
  \label{cor: effect IF}
\end{corollary}

Corollary~\ref{cor: effect IF} shows that inference for the effect decomposition must account for the covariances among the estimated counterfactual means and the observed outcome mean. In particular, under Assumption~\ref{asm: regularity}, the efficiency bound for $PIIE(\delta)$ equals $\E(D_{\psi,\delta}^2)+\E(D_{\theta,\delta}^2)-2\E(D_{\psi,\delta}D_{\theta,\delta})$, and therefore depends on the covariance between the two influence functions of $\psi(\delta)$ and $\theta(\delta)$. Next, we use the efficient influence functions to construct cross-fitted proximal debiased machine learning estimators, with bridge estimation bias controlled by the product-bias identity in \eqref{eq: exact bias}.

\subsection{Proximal debiased machine learning}
\label{sec: DML}

The influence function representation in \eqref{eq: IF} suggests estimating $\eta_j$ by averaging the doubly robust score $\phi_{j,\delta}$ evaluated using fitted bridges. By the exact bias identity in \eqref{eq: exact bias}, perturbing either bridge while holding the other at a solution to its observed bridge equation leaves the expected score unchanged. This implies Neyman orthogonality: at a pair satisfying both bridge equations, small perturbations of the bridges have no first-order effect on the expected score, and the bias from estimating both bridges depends only on the product of their errors. This property allows flexible bridge estimation while controlling the bias of the target estimator under suitable convergence-rate conditions. We use cross-fitting to separate bridge fitting from score evaluation \citep{Chernozhukov2018}.

Let $\cO_1,\ldots,\cO_n$ be independent and identically distributed observations. Independently of the observations, partition the index set $\{1,\ldots,n\}$ into a fixed number $K\geq2$ of folds $\cI_1,\ldots,\cI_K$, with sizes $n_k=|\cI_k|$ satisfying $n_k/n\longrightarrow\pi_k\in(0,1)$. For each $k\in\{1,\ldots,K\}$ and $j\in\{\psi,\theta\}$, estimate $(h_j,q_j)$ using only the training observations outside $\cI_k$, and denote the fitted bridges by $\hat h_j^{(-k)}$ and $\hat q_j^{(-k)}$. We use the same partition for both targets and define the proximal debiased machine learning (PDML) estimators by
\begin{equation}
    \hat\eta_j=\frac{1}{n}\sum_{k=1}^{K}\sum_{i\in\cI_k}\phi_{j,\delta}\left (\cO_i;\hat h_j^{(-k)},\hat q_j^{(-k)}\right ), \qquad
    \hat\mu=\frac{1}{n}\sum_{i=1}^{n}Y_i.
  \label{eq: PDML}
\end{equation}
Writing $\hat\psi(\delta)=\hat\eta_{\psi}$ and $\hat\theta(\delta)=\hat\eta_{\theta}$, we estimate $PIE(\delta)$, $PIIE(\delta)$, and $PIDE(\delta)$ by $\hat\psi(\delta)-\hat\mu$, $\hat\psi(\delta)-\hat\theta(\delta)$, and $\hat\theta(\delta)-\hat\mu$, respectively. These estimates satisfy the decomposition $\widehat{PIE}(\delta)=\widehat{PIIE}(\delta)+\widehat{PIDE}(\delta)$ exactly in every sample.

Additionally, applying the same cross-fitting procedure to the outcome-bridge and treatment-bridge identification representations in \eqref{eq: identification} yields proximal outcome regression (POR) and proximal weighting (PW) estimators, respectively. In contrast, the PDML estimator combines the policy average with a weighted residual correction, so its bias depends on the product of the two bridge estimation errors, as characterized by \eqref{eq: exact bias}.

For a square-integrable observed-data function $b$, we write $\|b\|_2 = \{\E[b^2(\cO)]\}^{1/2}$ and $\| b \|_{\infty} = \sup_{o\in \supp(\cO)} |b(o)|$. Norms and expectations involving fitted functions are evaluated over an independent observation from the true observed-data law, conditional on the corresponding training sample. For each $j\in\{\psi,\theta\}$, fix observed bridge solutions $h_j,q_j$ as reference functions common to all folds, and write $\phi_{j,\delta}=\phi_{j,\delta}(\cdot;h_j,q_j)$ and $\hat{\phi}_{j,\delta}^{(-k)}=\phi_{j,\delta}(\cdot;\hat h_j^{(-k)},\hat q_j^{(-k)})$. The following theorem establishes joint asymptotic linearity and normality of the PDML estimators.

\begin{theorem}[$\sqrt{n}$-consistency and joint asymptotic normality]
   Suppose that the conditions of Theorem~\ref{thm-id} hold, that $\E(Y^2)<\infty$, and that $\E(\phi_{j,\delta}^2)<\infty$ for $j\in\{\psi,\theta\}$. For each $j$ and each fold $k=1,\ldots,K$, write $\Delta h_j^{(-k)}=\hat h_j^{(-k)}-h_j$ and $\Delta q_j^{(-k)}=\hat q_j^{(-k)}-q_j$. Suppose that
   \begin{align}
      \|\Delta h_j^{(-k)}\|_2\,\|\Delta q_j^{(-k)}\|_2
      &=o_p(n^{-1/2}), \label{eq: rate condition}\\
     \|\hat\phi_{j,\delta}^{(-k)}-\phi_{j,\delta}\|_2
    &=o_p(1). \label{eq: score convergence}
  \end{align}
  Let $\boldsymbol{\eta}=(\psi(\delta),\theta(\delta),\mu)^{\mathsf T}$,
  $\hat{\boldsymbol{\eta}}=(\hat\eta_\psi,\hat\eta_\theta,\hat\mu)^{\mathsf T}$,
  and $\boldsymbol D_\delta=(D_{\psi,\delta},D_{\theta,\delta},D_\mu)^{\mathsf T}$.
  Then the PDML estimators in \eqref{eq: PDML} satisfy
  \begin{equation}
    \sqrt n(\hat{\boldsymbol{\eta}}-\boldsymbol{\eta})
    =\frac{1}{\sqrt n}\sum_{i=1}^n\boldsymbol D_\delta(\cO_i)+o_p(1) \ \xrightarrow{d}\ \cN(\boldsymbol 0,\Sigma_\delta),
    \qquad
    \Sigma_\delta=\E[\boldsymbol D_\delta\boldsymbol D_\delta^{\mathsf T}].
   \label{eq: joint CLT}
  \end{equation}
  The conclusion also holds if, for each $j$ and $k$, the ordinary product-rate condition~\eqref{eq: rate condition} is replaced by the projected product-rate condition
  \begin{equation}
    \min\!\left\{ \|T_j\Delta h_j^{(-k)}\|_2\,\|\Delta q_j^{(-k)}\|_2,\, \|\Delta h_j^{(-k)}\|_2\,\|T_j^*\Delta q_j^{(-k)}\|_2 \right\}=o_p(n^{-1/2}) \label{eq: projected rate condition}
  \end{equation}
  and \eqref{eq: score convergence} continues to hold. Under the additional conditions for local efficiency in Theorem~\ref{thm-EIF}, $\boldsymbol D_\delta$ is the efficient influence function for $\boldsymbol{\eta}$ in $\cM_{sp}$, and $\Sigma_\delta$ is the corresponding efficiency bound.
 \label{thm-DML}
\end{theorem}

Theorem~\ref{thm-DML} establishes $\sqrt{n}$-consistency and joint asymptotic normality without requiring the individual bridge estimators to converge at the parametric $\sqrt{n}$-rate. It suffices that the bridge errors satisfy either the ordinary product-rate condition~\eqref{eq: rate condition} or the weaker projected product-rate condition~\eqref{eq: projected rate condition}, and that the score-convergence condition~\eqref{eq: score convergence} holds. These requirements serve distinct purposes: the product-rate conditions make the conditional bias negligible relative to $n^{-1/2}$, whereas score convergence controls the additional sampling variation from evaluating fitted scores. In particular, Proposition~\ref{propo: score convergence} provides sufficient conditions under which the $L_2$ convergence of the fitted score in \eqref{eq: score convergence} holds. Furthermore, Section~\ref{sec: bridge estimation} establishes the regularized minimax bridge estimation that satisfies the projected product-rate condition~\eqref{eq: projected rate condition}. 

The ordinary product-rate condition~\eqref{eq: rate condition} holds, for example, if both bridge estimators converge at $o_p(n^{-1/4})$ in $L_2$. An analogous condition on the outcome regression and propensity score appears in the average treatment effect analysis of \cite{Chernozhukov2018}. In contrast, the conditional moment structure of the bridge equations allows a sharper bound on the bias:
\begin{align}
    \left|\E(\Delta h_j\Delta q_j)\right| &= \left|\left\langle T_j\Delta h_j,\Delta q_j\right\rangle\right|=\left|\left\langle\Delta h_j,T_j^*\Delta q_j\right\rangle\right| \notag \\
    &\leq\min\left\{\|T_j\Delta h_j\|_2\|\Delta q_j\|_2,\|\Delta h_j\|_2\|T_j^*\Delta q_j\|_2\right\},
  \label{eq: projected bias bound}
\end{align}
where the fold index is suppressed. Critically, because conditional expectation is an $L_2$ contraction, each product on the right-hand side of \eqref{eq: projected bias bound} is bounded by $\|\Delta h_j\|_2\,\|\Delta q_j\|_2$. Thus, the ordinary product-rate condition~\eqref{eq: rate condition} implies the projected product-rate condition~\eqref{eq: projected rate condition}, whereas the converse need not hold. Therefore, the projected condition relaxes the ordinary product-rate requirement by allowing the conditional projection of one bridge error, together with the other bridge error, to control the bias at order $o_p(n^{-1/2})$. 

The following proposition gives a sufficient condition for \eqref{eq: score convergence} by bounding the $L_2$ error of the fitted score, $\| \hat\phi_{j,\delta}^{(-k)}-\phi_{j,\delta} \|_2$, in terms of the two bridge errors.

\begin{proposition}[$L_2$ continuity of the doubly robust score]
   Fix $j\in\{\psi,\theta\}$. Suppose that for finite constants $\sigma_j, R_j, Q_j >0$ independent of $n$ and $k$,
   \begin{equation*}
       \E\!\left[\{Y-h_j(W,A,C_j)\}^2\mid Z,A,C_j\right]\leq\sigma_j^2,
       \qquad r_{j,\delta}\leq R_j
       \quad\text{almost surely},
    \end{equation*}
    where $r_{j,\delta}=g_{j,\delta}(A\mid W,C_j)/f(A\mid W,C_j)$, and suppose that $\|\hat q_j^{(-k)}\|_\infty\leq Q_j$ almost surely for each fold $k$. Then, 
    \begin{equation}
      \left\| \hat{\phi}_{j,\delta}^{(-k)}-\phi_{j,\delta} \right\|_2 
      \leq \left( \sqrt{R_j}+Q_j \right) \left\| \Delta h_j^{(-k)} \right\|_2 
      + \sigma_j\left\| \Delta q_j^{(-k)} \right\|_2.
    \label{eq: score continuity}
   \end{equation}
   Furthermore, if $\|\Delta h_j^{(-k)}\|_2=o_p(1)$ and $\|\Delta q_j^{(-k)}\|_2=o_p(1)$ for each $k$, the $L_2$ convergence of the doubly robust score in \eqref{eq: score convergence} is satisfied, i.e., $\| \hat\phi_{j,\delta}^{(-k)}-\phi_{j,\delta} \|_2=o_p(1)$.
 \label{propo: score convergence}
\end{proposition}

Theorem~\ref{thm-DML} implies the construction of confidence intervals for causal effects in \eqref{eq: effects}. For $i\in\cI_k$, define $\hat{\boldsymbol D}_i=(\hat\phi_{\psi}^{(-k)}(\cO_i)-\hat\psi,\hat\phi_{\theta}^{(-k)}(\cO_i)-\hat\theta,Y_i-\hat\mu)^{\mathsf T}$. Under Theorem~\ref{thm-DML}, a consistent covariance estimator is $\hat\Sigma_{\delta}=\frac{1}{n}\sum_{i=1}^{n}\hat{\boldsymbol D}_i\hat{\boldsymbol D}_i^{\mathsf T}$. For any constant vector $l \in \mathbb{R}^3$ with $l^{\mathsf T}\Sigma_{\delta}l>0$, an asymptotic $(1-\alpha)$ confidence interval for $l^{\mathsf T} \boldsymbol\eta$ is
\begin{equation}
    l^{\mathsf T}\hat{\boldsymbol\eta}\ \pm\ \Phi^{-1}\left (1-\frac{\alpha}{2}\right )\sqrt{\frac{l^{\mathsf T}\hat\Sigma_{\delta}l}{n}},
  \label{eq: covariance CI}
\end{equation}
where $\Phi$ is the standard normal distribution function. The vector coefficients $l$ for $PIE(\delta)$, $PIIE(\delta)$, and $PIDE(\delta)$ are $(1,0,-1)^{\mathsf T}$, $(1,-1,0)^{\mathsf T}$, and $(0,1,-1)^{\mathsf T}$, respectively. For joint inference on the effect decomposition, only two effects are linearly independent because $PIE(\delta) = PIIE(\delta) + PIDE(\delta)$.

\subsection{Estimation of the bridge functions}
\label{sec: bridge estimation}

The observed bridge equations~\eqref{eq: observed outcome bridge} and \eqref{eq: observed treatment bridge} are conditional moment restrictions, which can be estimated by regularized minimax methods \citep{dikkala2020minimax, ghassami2022minimax}. For each $j$, let $\cH_j$ and $\cG_j$ be the normed classes on $(W, A, C_j)$, and $\cQ_j$ and $\cF_j$ be normed classes on $(Z ,A, C_j)$. We propose the regularized bridge estimators under the stochastic intervention setting as follows:
\begin{align}
    \hat{h}_j^{(-k)} =& \arg\min_{h\in\cH_j}\sup_{f\in\cF_j}\bigg\{ \E_n^{(-k)}\left [2\{Y-h(W,A,C_j)\}f(Z,A,C_j)-f^2(Z,A,C_j)\right ] + \lambda_{h,j}\|h\|_{\cH_j}^2 \bigg\}, \label{eq: minimax h} \\
    \hat{q}_j^{(-k)} =& \arg\min_{q\in\cQ_j}\sup_{t\in\cG_j}\bigg\{\E_n^{(-k)}\left [2\{q(Z,A,C_j)t(W,A,C_j)-\mathcal K_{\delta}t(\cO)\}-t^2(W,A,C_j)\right ] + \lambda_{q,j}\|q\|_{\cQ_j}^2 \bigg\}. \label{eq: minimax q}
\end{align}
Here, $\E_n^{(-k)}$ is the training-sample average over observations outside $\cI_k$, the penalty terms $f^2(Z,A,C_j)$ and $t^2(W,A,C_j)$ regularize the test functions, and $\lambda_{h,j},\lambda_{q,j}>0$ regularize the bridge candidates. We perform all class selection, tuning, and fitting on the training samples. Notably, the treatment bridge estimation~\eqref{eq: minimax q} uses the identity $\E[q_j t]=\E[\mathcal K_{\delta} t]$ for all admissible test functions $t \in \cG_j$, and hence avoids estimating the conditional density ratio $r_{j,\delta}$.

For fixed bridge candidates $h$ and $q$, maximizing the population moment criteria over square-integrable test functions gives $\|T_j(h_j-h)\|_2^2$ and $\|T_j^*(q-q_j)\|_2^2$, respectively. This explains why \eqref{eq: minimax h} and \eqref{eq: minimax q} essentially control projected $L_2$ errors. For regularized minimax estimation leveraged in \eqref{eq: minimax h} and \eqref{eq: minimax q}, the test functions must approximate the corresponding conditional residuals, and the empirical processes and regularization terms must be controlled. Additionally, the treatment bridge requires control of the transformed class $\{\mathcal K_{\delta} t: t\in\cG_j\}$. In particular, if $r_{j,\delta}\leq R_j$, then
\begin{equation}
    \|\mathcal K_{\delta} t\|_2^2 \leq \E[\mathcal K_{\delta}(t^2)] = \E[r_{j,\delta}t^2(W,A,C_j)] \leq  R_j\|t\|_2^2.
  \label{eq: policy continuity}
\end{equation}
The bound~\eqref{eq: policy continuity} indicates that the policy-transformed norm can be controlled by the bridge norm, which is useful for transferring complexity bounds to the policy term.

Next, we give sufficient conditions for the minimax bridge estimators constructed in \eqref{eq: minimax h}-\eqref{eq: minimax q} to satisfy the projected product-rate condition~\eqref{eq: projected rate condition}. Following the source condition analysis of \cite{meza2025nested}, we consider the empirical $L_2$ ridge specialization of \eqref{eq: minimax h} and \eqref{eq: minimax q}: replace the bridge penalties $\lambda_{h,j}\|h\|_{\cH_j}^2$ and $\lambda_{q,j}\|q\|_{\cQ_j}^2$ by $\lambda_{h,j}\E_n^{(-k)}[h^2(W,A,C_j)]$ and $\lambda_{q,j}\E_n^{(-k)}[q^2(Z,A,C_j)]$, respectively. Since other penalties would impose extra assumptions in their own rate analysis, the following result concerns this specialization. Notably, our setting differs from the nested NPIV analysis of \cite{meza2025nested} in two respects. On the one hand, each bridge equation is estimated in one stage, so no error from an earlier estimated bridge enters its moment equation. On the other hand, the stochastic intervention introduces the policy-transformed test function $\mathcal K_{\delta} t$ into the treatment bridge minimax estimation, requiring empirical-process control of $\{\mathcal K_{\delta}t:t\in\cG_j\}$ in addition to the usual bridge classes.

\begin{assumption}[Critical radius]
    The bridge and test-function classes are uniformly bounded. The function classes arising in the empirical moments and penalties, specified in Supplementary Material, have critical radii admitting a common upper bound
    \begin{equation}
        \varepsilon_{j,n} = \widetilde O(n^{-\alpha_j}),\qquad \alpha_j\in(0,1/2],
      \label{eq: bridge critical radius}
    \end{equation}
    where $\widetilde O$ denotes $O$ up to logarithmic factors.
  \label{asm: bridge complexity}
\end{assumption}

The critical radius measures the localized complexity of the estimation problem, and $\alpha_j$ describes how rapidly this complexity bound decreases with sample size. For the treatment bridge, the bound also covers the policy-transformed test functions $\{\mathcal K_{\delta} t: t\in\cG_j\}$ introduced by the stochastic intervention. The formal definition and complete list of function classes are given in the Supplementary Material.

\begin{assumption}[Source conditions]
    There exist $\nu_{h,j},\nu_{q,j}>0$ and square-integrable functions $v_{h,j} \in \cH_j, v_{q,j} \in \cQ_j$, such that the observed bridges $h_j$ and $q_j$ satisfy
    \begin{equation}
        h_j=(T_j^*T_j)^{\nu_{h,j}/2}v_{h,j},\qquad q_j=(T_jT_j^*)^{\nu_{q,j}/2}v_{q,j}.
      \label{eq: bridge source conditions}
    \end{equation}
  \label{asm: bridge source}
\end{assumption}

\vspace{-1cm}
Assumption~\ref{asm: bridge source} controls the difficulty of recovering each bridge from its conditional moments. Taking conditional expectations can conceal substantial variation in a bridge function, making that variation difficult to recover from the observed data. The source condition limits the extent to which a bridge contains such variation that is difficult to recover. Its effect on the relationship between projected and ordinary $L_2$ convergence rates is summarized by
\begin{equation}
    \omega_{h,j}=\frac{\min\{\nu_{h,j},1\}}{1+\min\{\nu_{h,j},1\}},\qquad \omega_{q,j}=\frac{\min\{\nu_{q,j},1\}}{1+\min\{\nu_{q,j},1\}},
  \label{eq: source rate exponents}
\end{equation}
which both lie in $(0,1/2]$. Under the estimation conditions stated below, the projected errors have order $O_p(\varepsilon_{j,n})$, while the ordinary $L_2$ errors have orders $O_p(\varepsilon_{j,n}^{\omega_{h,j}})$ and $O_p(\varepsilon_{j,n}^{\omega_{q,j}})$, respectively. Hence, larger values of these exponents give faster ordinary $L_2$ convergence for a given projected convergence rate. The detailed discussions regarding how Assumption~\ref{asm: bridge source} controls the bridge estimation errors are provided in the Supplementary Material.

\begin{assumption}[Closedness]
    The conditional residuals generated by candidate bridges belong to the corresponding test-function classes, that is,
    \begin{equation}
        T_j(h_j - \cH_j) \subseteq \cF_j,
        \qquad T_j^*(\cQ_j-q_j) \subseteq \cG_j.
      \label{eq: critic closedness}
    \end{equation}
  \label{asm: bridge classes}
\end{assumption}

\vspace{-1cm}
Assumption~\ref{asm: bridge classes} ensures that the test-function classes are sufficiently rich to detect violations of the bridge equations. The following theorem gives convergence rates for the minimax bridge estimators constructed in \eqref{eq: minimax h}-\eqref{eq: minimax q} and establishes sufficient conditions under which these rates satisfy the projected product-rate requirement of Theorem~\ref{thm-DML}.

\begin{theorem}[Convergence rates for regularized minimax bridge estimators]
    Suppose that Assumptions~\ref{asm: bridge complexity}-\ref{asm: bridge classes} and Supplementary Assumption~\ref{asm: bridge estimation regularity} hold. For each $j\in\{\psi,\theta\}$, choose the regularization parameters of \eqref{eq: minimax h} and \eqref{eq: minimax q} as
    \begin{equation}
        \lambda_{h,j}\asymp\varepsilon_{j,n}^{2(1-\omega_{h,j})},\qquad \lambda_{q,j}\asymp\varepsilon_{j,n}^{2(1-\omega_{q,j})}.
      \label{eq: bridge tuning}
    \end{equation}
    Then, in each training fold, suppressing the fold index,
    \begin{align}
        \|T_j(\hat h_j-h_j)\|_2 &= O_p(\varepsilon_{j,n}),\qquad \|\hat h_j-h_j\|_2 = O_p(\varepsilon_{j,n}^{\omega_{h,j}}), \notag \\
        \|T_j^*(\hat q_j-q_j)\|_2 &= O_p(\varepsilon_{j,n}),\qquad \|\hat q_j-q_j\|_2 = O_p(\varepsilon_{j,n}^{\omega_{q,j}}).
      \label{eq: minimax source rates}
    \end{align}
    Furthermore, the projected product-rate condition~\eqref{eq: projected rate condition} of Theorem~\ref{thm-DML} holds whenever
    \begin{equation}
        \alpha_j\left [1+\max\{\omega_{h,j},\omega_{q,j}\}\right ]>\frac{1}{2}.
      \label{eq: source exponent condition}
    \end{equation}
  \label{thm: minimax bridge rates}
\end{theorem}

The rates in \eqref{eq: minimax source rates} yield a projected product-rate bound with order $O_p(\varepsilon_{j,n}^{1+\max\{\omega_{h,j},\omega_{q,j}\}})$ in the left-hand side of \eqref{eq: projected rate condition}. Furthermore, condition~\eqref{eq: source exponent condition} makes this bound $o_p(n^{-1/2})$, combining function-class complexity through $\alpha_j$ with source regularity through $\omega_{h,j}$ and $\omega_{q,j}$. Crucially, the maximum in \eqref{eq: source exponent condition} reflects the trade-off permitted by the projected product-rate condition~\eqref{eq: projected rate condition}: faster ordinary $L_2$ convergence of one bridge can compensate for slower convergence of the other.

When $\alpha_j=1/2$, condition~\eqref{eq: source exponent condition} holds for all positive source exponents $\nu_{h,j},\nu_{q,j}$. When both source exponents are at least one, it reduces to $\alpha_j>1/3$; for example, $\varepsilon_{j,n}=n^{-2/5}$ gives projected errors $O_p(n^{-2/5})$ and ordinary $L_2$ errors $O_p(n^{-1/5})$, yielding a projected product-rate bound $O_p(n^{-3/5})$ that satisfies \eqref{eq: projected rate condition}. Therefore, the projected product-rate condition~\eqref{eq: projected rate condition} can hold even when both bridges converge at rates slower than $n^{-1/4}$ in the ordinary $L_2$ norm. Together with score convergence and the remaining conditions of Theorem~\ref{thm-DML}, this yields $\sqrt{n}$-consistency and joint asymptotic normality of the PDML estimators.

\section{Simulation studies}
\label{sec: simulations}

\subsection{Design and implementation}

In this section, we evaluate the finite-sample performance of the proposed PDML estimator for $PIE(\delta)$, $PIIE(\delta)$, and $PIDE(\delta)$ under stochastic interventions in the presence of unmeasured confounding. The benchmarks are PDML with the true outcome and treatment bridges (Oracle PDML), the one-step approach of \cite{diaz2020causal}, denoted by DH, and DH with the unmeasured confounder observed (Oracle DH). These comparisons assess the additional error from bridge estimation and the consequences of ignoring unmeasured confounding. We present the considered data-generating processes in the Supplementary Material.

The PDML uses five-fold cross-fitting with common folds for estimating $\psi(\delta)$ and $\theta(\delta)$. The regularized minimax bridge estimation procedures use reproducing kernel Hilbert spaces (RKHSs) as the bridge and test-function candidate classes. Inputs are standardized within training samples. The outcome and treatment bridge penalties are selected separately by three-fold training-only cross-validation of the projected moment loss. To mimic reality, feasible estimation of the PDML does not use $U$ or the true bridges. In contrast, the Oracle PDML substitutes the true bridges into the proximal estimation.

As a comparison, the DH is implemented as a Gaussian randomized-shift extension of the one-step estimator of \cite{diaz2020causal}, including the correction for estimating the natural treatment distribution. It uses Gaussian regressions for conditional treatment and mediator densities in the linear setting, and ridge-regularized quadratic and Gaussian basis functions for outcome regression. In the non-linear setting, mediator regression conditions on treatment and includes the sinusoidal terms; the required densities are obtained by Gaussian quadrature and Bayes’ rule. The DH does not adjust for $U$, whereas $U$ is adjusted in the Oracle DH as a benchmark. 

Specifically, we repeat $1000$ Monte Carlo simulation runs per setting at each sample size $n=500,1000,2000$. We report Monte Carlo bias (Bias), mean squared error (MSE), empirical standard error (SE), average estimated standard error (ASE), coverage probability (CP), and average confidence interval length (CL). Bias and MSE average the estimation errors and their squares, respectively, and SE is the sample standard deviation across replications. The $95\%$ Wald confidence intervals use influence-function standard errors, computed from paired score differences when estimating effect contrasts.

\subsection{Results}

Table~\ref{tab: simulation results} shows that PDML has small bias for each effect in both settings: the largest absolute bias is $0.00062$ in the linear setting and $0.00201$ in the nonlinear setting. Its MSE decreases with sample size and remains close to that of Oracle PDML, with their ratio ranging from $0.975$ to $1.067$ across all $18$ combinations. Hence, the proposed regularized minimax bridge estimation incurs little additional error in these experiments, including when both the mediator and outcome models are nonlinear.

\begin{table}[!ht]
    \begingroup
    \renewcommand{\baselinestretch}{0.7}\selectfont
    \centering
    \caption{{\footnotesize Monte Carlo performance in the linear and nonlinear settings over $1000$ replications with $\delta=0.5$.}}
  \label{tab: simulation results}
    \fontsize{10}{11.2}\selectfont
    \setlength{\tabcolsep}{2.8pt}
    \renewcommand{\arraystretch}{1.02}
    \resizebox{\textwidth}{!}{
    \begin{tabular}{cllcccccc@{\hspace{8pt}}cccccc}
        \toprule
        & & & \multicolumn{6}{c}{Linear setting ($\rho=0$)} & \multicolumn{6}{c}{Nonlinear setting ($\rho=1$)} \\
        \cmidrule(lr){4-9}\cmidrule(lr){10-15}
        $n$ & Effect & Method & \shortstack[c]{Bias\\$(\times10^{-3})$} & \shortstack[c]{MSE\\$(\times10^{-4})$} & \shortstack[c]{SE\\$(\times10^{-2})$} & \shortstack[c]{ASE\\$(\times10^{-2})$} & \shortstack[c]{CP\\(\%)} & \shortstack[c]{CL\\$(\times10^{-2})$} & \shortstack[c]{Bias\\$(\times10^{-3})$} & \shortstack[c]{MSE\\$(\times10^{-4})$} & \shortstack[c]{SE\\$(\times10^{-2})$} & \shortstack[c]{ASE\\$(\times10^{-2})$} & \shortstack[c]{CP\\(\%)} & \shortstack[c]{CL\\$(\times10^{-2})$} \\
        \midrule
        \multirow{12}{*}{$500$} & \multirow{4}{*}{$PIE$} & PDML & \pmb{-0.11} & \pmb{3.85} & 1.96 & 1.74 & \pmb{90.7} & 6.83 & \pmb{1.54} & \pmb{4.25} & 2.06 & 1.82 & \pmb{91.4} & 7.12 \\
         &  & Oracle PDML & 0.07 & 3.85 & 1.96 & 1.90 & 94.1 & 7.45 & 0.46 & 4.26 & 2.07 & 1.99 & 93.8 & 7.79 \\
         &  & DH & 122.79 & 153.82 & 1.75 & 1.76 & 0.0 & 6.91 & 138.95 & 196.32 & 1.81 & 1.83 & 0.1 & 7.16 \\
         &  & Oracle DH & 0.00 & 3.09 & 1.76 & 1.76 & 95.4 & 6.89 & 0.13 & 3.44 & 1.85 & 1.82 & 94.2 & 7.15 \\
        \cmidrule(lr){2-15}
         & \multirow{4}{*}{$PIIE$} & PDML & \pmb{0.51} & \pmb{1.22} & 1.10 & 1.03 & \pmb{93.8} & 4.04 & \pmb{2.01} & \pmb{1.70} & 1.29 & 1.14 & \pmb{89.7} & 4.48 \\
         &  & Oracle PDML & -0.18 & 1.21 & 1.10 & 1.11 & 95.3 & 4.33 & 0.03 & 1.60 & 1.26 & 1.23 & 93.7 & 4.81 \\
         &  & DH & 73.66 & 86.01 & 5.64 & 4.16 & 47.2 & 16.31 & 84.44 & 148.15 & 8.77 & 5.50 & 50.5 & 21.57 \\
         &  & Oracle DH & 0.49 & 2.30 & 1.52 & 1.54 & 94.7 & 6.05 & 1.29 & 6.39 & 2.53 & 2.05 & 94.0 & 8.02 \\
        \cmidrule(lr){2-15}
         & \multirow{4}{*}{$PIDE$} & PDML & \pmb{-0.62} & \pmb{2.39} & 1.55 & 1.39 & \pmb{92.7} & 5.44 & \pmb{-0.47} & \pmb{2.49} & 1.58 & 1.41 & \pmb{92.2} & 5.52 \\
         &  & Oracle PDML & 0.25 & 2.33 & 1.53 & 1.47 & 94.2 & 5.78 & 0.43 & 2.45 & 1.56 & 1.51 & 94.1 & 5.90 \\
         &  & DH & 49.12 & 55.76 & 5.63 & 4.11 & 65.9 & 16.13 & 54.51 & 104.49 & 8.65 & 5.49 & 71.2 & 21.54 \\
         &  & Oracle DH & -0.49 & 3.43 & 1.85 & 1.78 & 93.6 & 7.00 & -1.16 & 6.84 & 2.61 & 2.20 & 93.6 & 8.62 \\
        \midrule
        \multirow{12}{*}{$1000$} & \multirow{4}{*}{$PIE$} & PDML & \pmb{-0.34} & \pmb{1.87} & 1.37 & 1.28 & \pmb{92.9} & 5.03 & \pmb{1.58} & \pmb{2.01} & 1.41 & 1.34 & \pmb{93.3} & 5.26 \\
         &  & Oracle PDML & 0.13 & 1.92 & 1.39 & 1.35 & 94.3 & 5.27 & 0.17 & 1.98 & 1.41 & 1.40 & 95.7 & 5.50 \\
         &  & DH & 122.89 & 152.58 & 1.25 & 1.22 & 0.0 & 4.80 & 138.21 & 192.43 & 1.19 & 1.25 & 0.0 & 4.90 \\
         &  & Oracle DH & 0.34 & 1.53 & 1.24 & 1.19 & 93.3 & 4.67 & 0.23 & 1.52 & 1.23 & 1.24 & 94.8 & 4.85 \\
        \cmidrule(lr){2-15}
         & \multirow{4}{*}{$PIIE$} & PDML & \pmb{0.23} & \pmb{0.67} & 0.82 & 0.76 & \pmb{92.5} & 2.96 & \pmb{1.27} & \pmb{0.80} & 0.89 & 0.83 & \pmb{94.0} & 3.27 \\
         &  & Oracle PDML & 0.03 & 0.65 & 0.81 & 0.79 & 94.1 & 3.08 & 0.02 & 0.77 & 0.88 & 0.87 & 94.3 & 3.40 \\
         &  & DH & 72.05 & 62.07 & 3.19 & 2.82 & 21.5 & 11.04 & 82.67 & 83.81 & 3.94 & 3.32 & 25.5 & 13.00 \\
         &  & Oracle DH & -0.13 & 1.03 & 1.02 & 1.01 & 93.6 & 3.95 & 0.19 & 1.71 & 1.31 & 1.29 & 94.0 & 5.07 \\
        \cmidrule(lr){2-15}
         & \multirow{4}{*}{$PIDE$} & PDML & \pmb{-0.58} & \pmb{1.13} & 1.06 & 1.01 & \pmb{93.5} & 3.97 & \pmb{0.31} & \pmb{1.21} & 1.10 & 1.03 & \pmb{93.7} & 4.02 \\
         &  & Oracle PDML & 0.10 & 1.13 & 1.06 & 1.04 & 95.0 & 4.09 & 0.15 & 1.19 & 1.09 & 1.06 & 94.5 & 4.17 \\
         &  & DH & 50.84 & 36.02 & 3.19 & 2.80 & 47.5 & 10.97 & 55.54 & 46.18 & 3.92 & 3.32 & 52.3 & 13.01 \\
         &  & Oracle DH & 0.47 & 1.49 & 1.22 & 1.18 & 95.2 & 4.64 & 0.04 & 1.96 & 1.40 & 1.41 & 94.6 & 5.54 \\
        \midrule
        \multirow{12}{*}{$2000$} & \multirow{4}{*}{$PIE$} & PDML & \pmb{-0.22} & \pmb{0.93} & 0.96 & 0.93 & \pmb{93.3} & 3.63 & \pmb{1.01} & \pmb{1.00} & 0.99 & 0.97 & \pmb{94.4} & 3.82 \\
         &  & Oracle PDML & 0.01 & 0.95 & 0.97 & 0.96 & 94.2 & 3.74 & -0.14 & 0.99 & 0.99 & 1.00 & 95.4 & 3.91 \\
         &  & DH & 122.44 & 150.67 & 0.87 & 0.85 & 0.0 & 3.32 & 138.68 & 193.10 & 0.88 & 0.87 & 0.0 & 3.43 \\
         &  & Oracle DH & -0.04 & 0.69 & 0.83 & 0.83 & 95.2 & 3.24 & 0.21 & 0.76 & 0.87 & 0.86 & 95.1 & 3.37 \\
        \cmidrule(lr){2-15}
         & \multirow{4}{*}{$PIIE$} & PDML & \pmb{0.20} & \pmb{0.31} & 0.56 & 0.54 & \pmb{94.5} & 2.13 & \pmb{1.09} & \pmb{0.39} & 0.62 & 0.60 & \pmb{94.4} & 2.37 \\
         &  & Oracle PDML & 0.05 & 0.30 & 0.55 & 0.56 & 95.1 & 2.19 & 0.08 & 0.37 & 0.61 & 0.61 & 94.6 & 2.40 \\
         &  & DH & 73.69 & 59.44 & 2.27 & 1.93 & 6.1 & 7.55 & 81.91 & 74.96 & 2.81 & 2.41 & 9.1 & 9.44 \\
         &  & Oracle DH & -0.10 & 0.47 & 0.68 & 0.68 & 94.2 & 2.65 & 0.25 & 0.77 & 0.88 & 0.87 & 95.1 & 3.41 \\
        \cmidrule(lr){2-15}
         & \multirow{4}{*}{$PIDE$} & PDML & \pmb{-0.42} & \pmb{0.57} & 0.75 & 0.73 & \pmb{93.5} & 2.84 & \pmb{-0.08} & \pmb{0.63} & 0.79 & 0.74 & \pmb{93.2} & 2.90 \\
         &  & Oracle PDML & -0.04 & 0.58 & 0.76 & 0.74 & 93.4 & 2.91 & -0.22 & 0.61 & 0.78 & 0.75 & 94.1 & 2.96 \\
         &  & DH & 48.75 & 28.93 & 2.27 & 1.92 & 24.1 & 7.53 & 56.77 & 40.03 & 2.80 & 2.41 & 29.2 & 9.45 \\
         &  & Oracle DH & 0.06 & 0.68 & 0.82 & 0.81 & 92.8 & 3.16 & -0.04 & 0.91 & 0.96 & 0.96 & 94.5 & 3.76 \\
        \bottomrule
    \end{tabular}
    }
    \par\vspace{0.4em}
    \begin{minipage}{\textwidth}
        Here, SE is the empirical standard error; ASE is the average estimated standard error; CP is the coverage probability of nominal $95\%$ Wald confidence intervals; CL is their average length. The original values are obtained by multiplying the displayed entries by the factors indicated in the column headings. Boldface marks the smaller absolute bias and MSE, and the coverage probability closer to the nominal $95\%$ when comparing the two feasible estimators, PDML with DH.
    \end{minipage}
    \endgroup
\end{table}

In contrast, DH exhibits substantial positive bias that persists as the sample size increases. At $n=2000$, its biases for $(PIE,PIIE,PIDE)$ are $(0.1224,0.0737,0.0487)$ in the linear setting and $(0.1387,0.0819,0.0568)$ in the nonlinear setting. Across all settings, the MSE of DH is $23.3$-$193.7$ times that of PDML. As a benchmark, the Oracle DH has small bias when $U$ is observed, whereas PDML achieves small bias using proxies without observing $U$.

Notably, PDML also substantially improves coverage relative to DH. At $n=2000$, PDML coverage ranges from $93.2\%$ to $94.5\%$ and is close to the nominal coverage level, whereas DH coverage is $0\%$ for $PIE$ and $6.1$-$29.2\%$ for $PIIE$ and $PIDE$. Nevertheless, the improved mediation coverage does not rely on wider intervals: PDML produces shorter confidence intervals for $PIIE$ and $PIDE$ than both DH and Oracle DH throughout. Additionally, PDML has a smaller MSE for mediation effects than Oracle DH, although Oracle DH has a smaller MSE for $PIE$.

\begin{figure}[!ht]
    \begingroup
    \renewcommand{\baselinestretch}{0.9}\selectfont
    \centering
    \caption{{\footnotesize Estimation errors over $1000$ replications for each estimator, data-generating process (DGP), and sample size, with $\delta=0.5$. The dashed red line indicates zero residual.}}
    \includegraphics[width=1\linewidth]{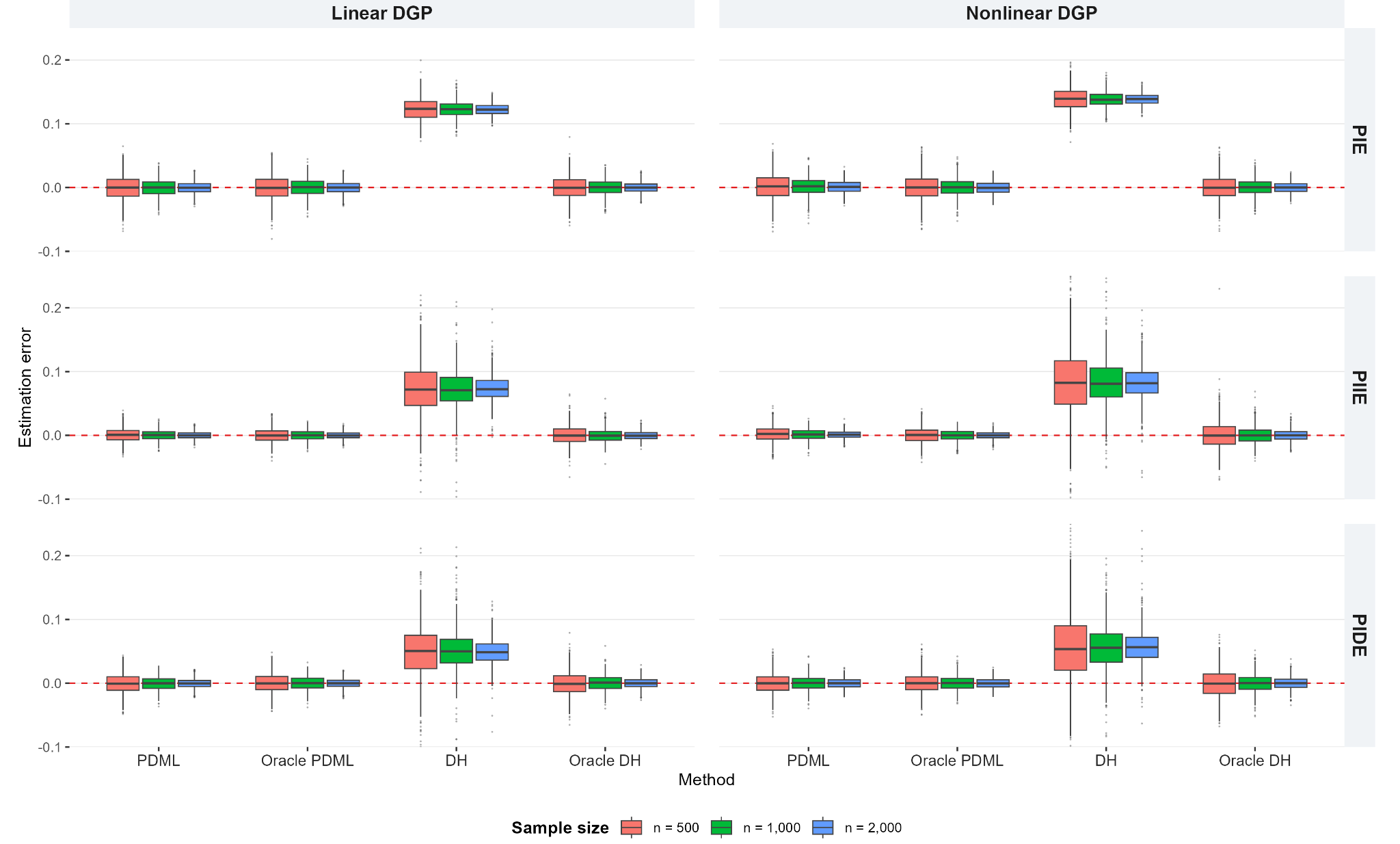}
  \label{fig: simulation residuals}
    \endgroup
\end{figure}

Figure~\ref{fig: simulation residuals} shows that PDML and the oracle estimates concentrate near their true values as the sample size increases. In contrast, DH remains displaced from true values, and its estimates for mediation effects exhibit greater dispersion. These results support the use of proximal estimation to reduce bias and improve inference for stochastic intervention effects when confounding is unmeasured.

\section{Application to the National Job Corps Study}
\label{sec: jobcorps}

The Job Corps program provides academic instruction, vocational training, and employment services to economically disadvantaged young people aged 16-24 in the United States \citep{schochet2008does}. In this study, we consider how a program with limited places for additional instruction might allocate them among trainees who have already spent substantial time in class. Would extending their training reduce subsequent arrests, and how much of any reduction would operate through employment?

\subsection{Study population and stochastic training policies}

In this study, we use the replication data of \cite{huber2020direct}. Among $10775$ applicants with observed employment and arrest outcomes, $4000$ recorded positive classroom hours in the first year. We estimate effects for these applicants with positive training hours in the first year. The treatment $A$ is the number of hours of academic or vocational instruction during that first year, the mediator $M$ is the percentage of weeks employed in year two, and the outcome $Y$ is the number of arrests in year four. In the dataset, the training median is $966$ hours, trainees are employed for an average of $44.1\%$ of weeks in year two, and there are $15.25$ arrests per 100 trainees in year four.

Each stochastic intervention corresponds to a training policy specifying who is eligible for additional instruction, the probability of receiving it, and the number of hours added. A trainee with natural training hours $a$ is set to be eligible to possibly receive additional instruction if $800<a<\delta$, where each eligible trainee receives an extension with probability $p$. Those selected receive $320$, $480$, or $640$ additional hours with equal probability, equivalent to $8$, $12$, or $16$ weeks of instruction at $40$ hours per week. All other trainees retain their usual hours. Let $I_{\delta}(a)=I\{800<a<\delta\}$, let $\mathcal H=\{320,480,640\}$, and write $\Delta_t$ for the point mass at $t$. At a given allocation probability $p$, the above stochastic policy kernel $K_{\delta}$ is given by
\begin{equation}
    K_{\delta}(\cdot|a,x)=\left [1-pI_{\delta}(a)\right ]\Delta_a(\cdot)+\frac{pI_{\delta}(a)}{3}\sum_{h\in\mathcal H}\Delta_{a+h}(\cdot).
  \label{eq: jobcorps policy}
\end{equation}
Here, $\delta$ limits eligibility, and a trainee's hours after the extension may exceed $\delta$. We consider nine upper eligibility thresholds $\delta$ from $1600$ to $2000$ hours in increments of $50$, each with three allocation probabilities $p=0.50$, $0.75$, or $0.90$. Raising $\delta$ expands eligibility, whereas raising $p$ allocates more extensions within the same eligible group.

\subsection{Unmeasured confounding and proxy selection}

The National Job Corps Study randomized access to the program. Among trainees who enrolled, first-year classroom hours ($A$) depended in part on how long they stayed. In this study, two possible sources of unmeasured confounding $U$ may simultaneously influence $A$, $M$, and $Y$. Specifically, motivation to complete a qualification may influence persistence in training, the percentage of weeks employed in year two ($M$), and subsequent arrest risk \citep{huber2020direct}; while prior justice-system involvement may also affect $A$, $M$, and the number of arrests in year four ($Y$). For example, supervision requirements may restrict the time available for classes and paid work while increasing subsequent contact with law enforcement. In addition, the observed baseline covariates $X$ comprise age, sex, race and ethnicity, years of schooling, high school diploma indicators, whether English was the trainee's native language, parenthood, average weekly gross earnings, household size, household income category, and an indicator of fair or poor health. To evaluate the total, indirect, and direct effects of the considered stochastic policies, we use the established proximal framework to address the unmeasured confounding by $U$ that may persist after adjustment for $X$.

As the treatment-inducing proxy $Z$, we use the time that the recruiter spent discussing Job Corps with the applicant. The length of this discussion may reflect an applicant's interest in the program and the practical arrangements needed to attend. The discussion may also influence the amount of training the applicant receives. \cite{huber2020direct} identified recruiter interactions as potential indicators of motivation, and \cite{dukes2023proximal} used discussion time as a treatment-inducing proxy in the Job Corps analysis. Hence, given $U$ and $X$, the discussion time with the recruiter influences later employment and arrests only through the training received. As the outcome-inducing proxy $W$, we use the baseline report of prior arrests, excluding minor motor-vehicle violations. Prior arrests are predictive of future arrests. Note that ongoing supervision and other circumstances surrounding a prior arrest may shape an applicant's conversations with recruiters, attendance in class, and subsequent employment. Once $U$ and $X$ account for those circumstances, the survey response on prior arrests adds no further information about recruiter discussion time, training hours, or subsequent employment.

\begin{table}[!ht]
    \centering
    \begingroup
    \renewcommand{\baselinestretch}{0.7}\selectfont
    \caption{{\footnotesize Estimated changes in fourth-year arrests per 100 trainees. Trainees with $800<A<\delta$ first-year training hours receive additional instruction with probability $p$.}}
    \label{tab: jobcorps effects}
    \fontsize{10}{11.2}\selectfont
    \renewcommand{\arraystretch}{1.02}
    \setlength{\tabcolsep}{5pt}
    \scalebox{0.8635}{%
    \begin{tabular}{@{}ccccc@{\hspace{7pt}}ccc@{\hspace{7pt}}ccc@{\hspace{7pt}}c@{}}
        \toprule
        & & \multicolumn{3}{c}{$p=0.50$} & \multicolumn{3}{c}{$p=0.75$} & \multicolumn{3}{c}{$p=0.90$} & \\
        \cmidrule(lr){3-5}\cmidrule(lr){6-8}\cmidrule(lr){9-11}
        Effect & $\delta$ & Est. & SE & $95\%$ CI & Est. & SE & $95\%$ CI & Est. & SE & $95\%$ CI & $p$-value \\
        \midrule
        $PIE$ & $1600$ & $-0.324$ & $0.147$ & $(-0.613,-0.036)$ & $-0.486$ & $0.221$ & $(-0.919,-0.053)$ & $-0.583$ & $0.265$ & $(-1.103,-0.064)$ & $\mathbf{0.028}$ \\
         & $1650$ & $-0.336$ & $0.153$ & $(-0.636,-0.037)$ & $-0.505$ & $0.230$ & $(-0.955,-0.055)$ & $-0.606$ & $0.275$ & $(-1.146,-0.066)$ & $\mathbf{0.028}$ \\
         & $1700$ & $-0.356$ & $0.156$ & $(-0.661,-0.051)$ & $-0.534$ & $0.234$ & $(-0.992,-0.076)$ & $-0.641$ & $0.280$ & $(-1.190,-0.091)$ & $\mathbf{0.022}$ \\
         & $1750$ & $-0.382$ & $0.170$ & $(-0.714,-0.049)$ & $-0.572$ & $0.254$ & $(-1.071,-0.074)$ & $-0.687$ & $0.305$ & $(-1.285,-0.089)$ & $\mathbf{0.024}$ \\
         & $1800$ & $-0.389$ & $0.174$ & $(-0.730,-0.048)$ & $-0.583$ & $0.261$ & $(-1.095,-0.072)$ & $-0.700$ & $0.313$ & $(-1.314,-0.086)$ & $\mathbf{0.025}$ \\
         & $1850$ & $-0.402$ & $0.181$ & $(-0.757,-0.046)$ & $-0.603$ & $0.272$ & $(-1.136,-0.069)$ & $-0.723$ & $0.327$ & $(-1.363,-0.083)$ & $\mathbf{0.027}$ \\
         & $1900$ & $-0.402$ & $0.192$ & $(-0.779,-0.026)$ & $-0.604$ & $0.288$ & $(-1.169,-0.039)$ & $-0.724$ & $0.346$ & $(-1.403,-0.046)$ & $\mathbf{0.036}$ \\
         & $1950$ & $-0.417$ & $0.201$ & $(-0.812,-0.022)$ & $-0.625$ & $0.302$ & $(-1.217,-0.033)$ & $-0.750$ & $0.363$ & $(-1.461,-0.039)$ & $\mathbf{0.039}$ \\
         & $2000$ & $-0.426$ & $0.206$ & $(-0.829,-0.022)$ & $-0.638$ & $0.309$ & $(-1.244,-0.033)$ & $-0.766$ & $0.371$ & $(-1.493,-0.039)$ & $\mathbf{0.039}$ \\
        \midrule
       $PIIE$ & $1600$ & $-0.109$ & $0.051$ & $(-0.210,-0.008)$ & $-0.163$ & $0.077$ & $(-0.315,-0.012)$ & $-0.196$ & $0.093$ & $(-0.377,-0.015)$ & $\mathbf{0.034}$ \\
         & $1650$ & $-0.114$ & $0.053$ & $(-0.219,-0.009)$ & $-0.171$ & $0.080$ & $(-0.328,-0.014)$ & $-0.205$ & $0.096$ & $(-0.393,-0.017)$ & $\mathbf{0.033}$ \\
         & $1700$ & $-0.117$ & $0.055$ & $(-0.224,-0.009)$ & $-0.175$ & $0.082$ & $(-0.336,-0.014)$ & $-0.210$ & $0.099$ & $(-0.403,-0.017)$ & $\mathbf{0.033}$ \\
         & $1750$ & $-0.127$ & $0.059$ & $(-0.242,-0.011)$ & $-0.190$ & $0.088$ & $(-0.363,-0.017)$ & $-0.228$ & $0.106$ & $(-0.436,-0.020)$ & $\mathbf{0.032}$ \\
         & $1800$ & $-0.131$ & $0.061$ & $(-0.251,-0.011)$ & $-0.196$ & $0.092$ & $(-0.376,-0.017)$ & $-0.236$ & $0.110$ & $(-0.451,-0.020)$ & $\mathbf{0.032}$ \\
         & $1850$ & $-0.134$ & $0.063$ & $(-0.258,-0.010)$ & $-0.201$ & $0.095$ & $(-0.387,-0.015)$ & $-0.241$ & $0.114$ & $(-0.464,-0.018)$ & $\mathbf{0.034}$ \\
         & $1900$ & $-0.143$ & $0.067$ & $(-0.275,-0.011)$ & $-0.214$ & $0.101$ & $(-0.412,-0.016)$ & $-0.257$ & $0.121$ & $(-0.494,-0.019)$ & $\mathbf{0.034}$ \\
         & $1950$ & $-0.150$ & $0.070$ & $(-0.288,-0.012)$ & $-0.224$ & $0.106$ & $(-0.431,-0.018)$ & $-0.269$ & $0.127$ & $(-0.518,-0.021)$ & $\mathbf{0.033}$ \\
         & $2000$ & $-0.156$ & $0.072$ & $(-0.298,-0.014)$ & $-0.234$ & $0.109$ & $(-0.447,-0.021)$ & $-0.281$ & $0.130$ & $(-0.536,-0.025)$ & $\mathbf{0.032}$ \\
        \midrule
        $PIDE$ & $1600$ & $-0.215$ & $0.154$ & $(-0.517,0.087)$ & $-0.323$ & $0.231$ & $(-0.776,0.130)$ & $-0.387$ & $0.278$ & $(-0.931,0.157)$ & $0.163$ \\
         & $1650$ & $-0.223$ & $0.159$ & $(-0.534,0.089)$ & $-0.334$ & $0.238$ & $(-0.801,0.134)$ & $-0.401$ & $0.286$ & $(-0.961,0.160)$ & $0.162$ \\
         & $1700$ & $-0.239$ & $0.161$ & $(-0.554,0.076)$ & $-0.359$ & $0.241$ & $(-0.831,0.114)$ & $-0.431$ & $0.289$ & $(-0.998,0.137)$ & $0.137$ \\
         & $1750$ & $-0.255$ & $0.174$ & $(-0.596,0.086)$ & $-0.382$ & $0.261$ & $(-0.894,0.129)$ & $-0.459$ & $0.313$ & $(-1.072,0.155)$ & $0.143$ \\
         & $1800$ & $-0.258$ & $0.178$ & $(-0.608,0.092)$ & $-0.387$ & $0.268$ & $(-0.912,0.138)$ & $-0.464$ & $0.321$ & $(-1.094,0.165)$ & $0.148$ \\
         & $1850$ & $-0.268$ & $0.186$ & $(-0.632,0.097)$ & $-0.402$ & $0.279$ & $(-0.948,0.145)$ & $-0.482$ & $0.335$ & $(-1.138,0.174)$ & $0.150$ \\
         & $1900$ & $-0.260$ & $0.196$ & $(-0.644,0.125)$ & $-0.390$ & $0.294$ & $(-0.967,0.187)$ & $-0.468$ & $0.353$ & $(-1.160,0.224)$ & $0.185$ \\
         & $1950$ & $-0.267$ & $0.206$ & $(-0.671,0.136)$ & $-0.401$ & $0.309$ & $(-1.006,0.205)$ & $-0.481$ & $0.371$ & $(-1.207,0.246)$ & $0.195$ \\
         & $2000$ & $-0.270$ & $0.210$ & $(-0.681,0.142)$ & $-0.405$ & $0.315$ & $(-1.022,0.213)$ & $-0.486$ & $0.378$ & $(-1.226,0.255)$ & $0.199$ \\
        \bottomrule
    \end{tabular}}
    \par\smallskip
    \begin{minipage}{\linewidth}
        \fontsize{10}{11.4}\selectfont\raggedright
        Here, Est. denotes the PDML estimate, SE represents its standard error, and CI is the Wald confidence interval. Each p-value applies to all three allocation probabilities at the indicated eligibility threshold. Boldface indicates a two-sided Wald p-value below $0.05$.
    \end{minipage}
    \endgroup
\end{table}

\subsection{Estimated effects}

We use the proposed PDML to estimate the total, indirect, and direct effects of each considered stochastic training policy specified by \eqref{eq: jobcorps policy}. The outcome and treatment bridges are obtained by regularized minimax estimation using RKHSs as candidate function classes. The PDML uses the five cross-fitting folds, and we select the bridge penalties by three-fold cross-validation within each training fold. We report effects as changes in the number of fourth-year arrests per $100$ trainees, averaged over all $4000$ trainees in the analysis.

\begin{figure}[!ht]
    \centering
    \renewcommand{\baselinestretch}{0.7}\selectfont
    \caption{{\footnotesize Estimated changes in fourth-year arrests per $100$ trainees as the upper eligibility threshold $\delta$ increases, with allocation probability $p=0.75$. Bars give $95\%$ Wald confidence intervals. Filled points indicate those confidence intervals that exclude zero.}}
  \label{fig: jobcorps effects}
    \includegraphics[width=0.8\linewidth]{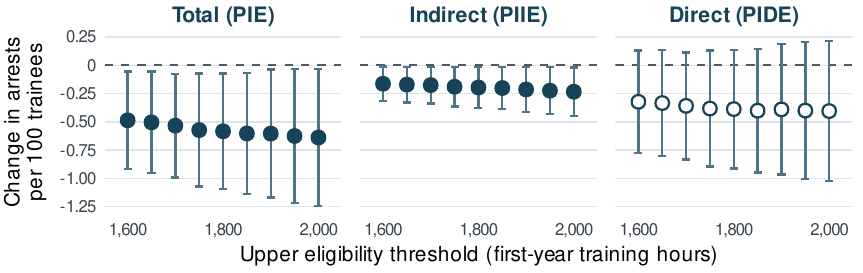}
\end{figure}

Table~\ref{tab: jobcorps effects} reports the estimated effects for all $27$ stochastic policies defined by the nine eligibility thresholds $\delta$ and three allocation probabilities $p$. Under every policy, both the total effect on fourth-year arrests and the indirect effect through year-two employment are negative and statistically significant at the $95\%$ level. In contrast, the estimated direct effects are also negative, but none is statistically significant, as each $95\%$ confidence interval includes zero. Figure~\ref{fig: jobcorps effects} illustrates this pattern at $p=0.75$. As the upper eligibility threshold increases from $1600$ to $2000$ hours, the estimated total reduction rises from $0.486$ to $0.638$ arrests per $100$ trainees, and the estimated reduction through employment rises from $0.163$ to $0.234$ arrests. At a fixed $\delta$, increasing $p$ allocates additional training to a larger share of eligible trainees. Because each trainee's effect score is proportional to $p$, the effect estimate and its standard error scale by the same factor, giving the same two-sided Wald p-value at all three allocation probabilities. These findings indicate that extending first-year Job Corps training significantly reduces the number of fourth-year arrests, both overall and indirectly through changes in year-two employment.

In the Job Corps analysis, our estimates suggest that extending first-year training significantly reduces fourth-year arrests in part through year-two employment, a pathway for which \cite{dukes2023proximal} and \cite{huber2020direct} found little evidence. The comparison with \cite{huber2020direct} turns on how confounding is addressed. In the same cohort, their analysis relied on the absence of unmeasured confounding, whereas our analysis accounts for unmeasured common causes of training duration, subsequent employment, and arrests under stated proxy assumptions. Although \cite{dukes2023proximal} also used proxies to address unmeasured confounding, they considered only a deterministic intervention on whether to attend any first-year training, and did not find a significant indirect effect in their setting. In contrast, our proximal framework evaluates stochastic interventions, including deterministic assignments as a special case, and finds that the total and indirect effects are significant.

\subsection*{Data availability}

The dataset and code are available at \href{https://github.com/YangBAI330/Proximal-Stochastic-Interventions}{GitHub}.

\subsection*{Funding}

The authors were partially supported by the National Key R\&D Program of China (2024YFA1015600), the National Natural Science Foundation of China (12471266 and U23A2064), and the Singapore MOE AcRF Tier 1 grant (A-8002935-00-00).

\bibliographystyle{apalike}
\bibliography{proximal_stochastic_intervention}

\clearpage
\begin{bibunit}[apalike]
\appendix
\numberwithin{equation}{section}
\section*{Supplementary Material for ``Direct and Indirect Effects of Stochastic Interventions under Unmeasured Confounding''}

\vspace{1cm}

\makeatletter
{\@bspreauthor \@author \@bspostauthor}
\makeatother

\vspace{1cm}
\section{Proof of Theorem~\ref{thm-id}}
\label{app: inference proofs}

Before proving Theorem~\ref{thm-id}, we present the proofs of Lemmas~\ref{lem: latent observed bridges} and \ref{lem: exact bias}. The following proofs hold for each $j\in\{\psi,\theta\}$. We use $c$ for a value of $C_j$, and $x$ for the value of the baseline covariate $X$ in $c$. 

\subsection*{Proof of Lemma~\ref{lem: latent observed bridges}}

\noindent\textit{(i) Outcome confounding bridge.}
Let $h_j^{\circ}$ satisfy the latent outcome bridge equation~\eqref{eq: latent outcome bridge}. Then, we have that
\begin{align*}
    \E(Y\mid Z,A,C_j)
    &= \E\left [ \E(Y\mid Z,A,U,C_j)\mid Z,A,C_j \right ] \\
    &= \E\left [ \E(Y\mid A,U,C_j)\mid Z,A,C_j \right ] \\
    &= \E\left \{ \E\left [ h_j^{\circ}(W,A,C_j)\mid A,U,C_j \right ]\mid Z,A,C_j \right \} \\
    &= \E\left \{ \E\left [ h_j^{\circ}(W,A,C_j)\mid Z,A,U,C_j \right ]\mid Z,A,C_j \right \} \\
    &= \E\left [ h_j^{\circ}(W,A,C_j)\mid Z,A,C_j \right ].
\end{align*}
The first and last equalities follow by iterated expectation. The second equality uses $Y\indep Z\mid A, U, C_j$ from Assumption~\ref{asm: proxies}(i), and the third equality substitutes the latent outcome bridge equation. For the fourth equality, $W\indep (A,Z)\mid U,C_j$ in Assumption~\ref{asm: proxies}(ii) implies $W\indep Z\mid A,U,C_j$. Therefore, $h_j^{\circ}$ satisfies the observed outcome bridge equation~\eqref{eq: observed outcome bridge}.

\noindent\textit{(ii) Treatment confounding bridge.}
Let $q_j^{\circ}$ satisfy the latent treatment bridge equation~\eqref{eq: latent treatment bridge}. For every measurable treatment set $B$, the iterated expectation gives
\begin{align*}
    \PP(A_{\delta}\in B\mid U,W,C_j)
    =& \E\left [ \PP(A_{\delta}\in B\mid U,A,W,C_j) \mid U,W,C_j \right ] \\
    =& \E\left [ \PP(A_{\delta}\in B\mid U,A,C_j) \mid U,W,C_j \right ] \\
    =& \E\left [ \PP(A_{\delta}\in B\mid U,A,C_j) \mid U,C_j \right ] = \PP(A_{\delta}\in B\mid U,C_j),
\end{align*}
which implies that $W\indep A_{\delta}\mid U,C_j$. Here, the second equality is because $A_{\delta}$ is a random draw from $K_{\delta}(\cdot|A, X)$ and $C_j$ includes $X$, and the third equality sign is due to $W\indep A\mid U, C_j$ from Assumption~\ref{asm: proxies}(ii).

Based on $W\indep A\mid U, C_j$ and $W\indep A_{\delta}\mid U,C_j$, averaging the conditional densities of $A$ and $A_{\delta}$ within strata of $U,C_j$, over $U\mid W=w,C_j=c$ now gives
\begin{align}
    f(a|w,c) &= \int f(a|u,c)\mathrm{d}F(u|w,c), \label{eq: density A} \\
    g_{j,\delta}(a|w,c) &= \int g_{j,\delta}(a|u,c)\mathrm{d}F(u|w,c). \label{eq: density A_delta}
\end{align}
Note that \eqref{eq: density A}-\eqref{eq: density A_delta} and Assumption~\ref{asm: support} imply the conditional absolute continuity within strata of $W, C_j$. Indeed, if a set has zero natural treatment probability given $w,c$, then \eqref{eq: density A} implies that it has zero natural treatment probability given $u,c$ for almost every $u$ under $F(\cdot|w,c)$. By Assumption~\ref{asm: support}, this set has zero intervention treatment probability given $u,c$ for almost every $u$ under $F(\cdot|w,c)$, and then \eqref{eq: density A_delta} indicates that it has zero intervention treatment probability given $w,c$.

For almost every $(a,w,c)$ under the natural law, Bayes' rule and $W\indep A\mid U,C_j$ give
\begin{equation*}
    \mathrm{d}F(u|a,w,c)
    =\frac{f(a|u,w,c)}{f(a|w,c)}\mathrm{d}F(u|w,c)
    =\frac{f(a|u,c)}{f(a|w,c)}\mathrm{d}F(u|w,c).
\end{equation*}
It follows that
\begin{align*}
    &\E\left [ q_j^{\circ}(Z,a,c)\mid A=a,W=w,C_j=c \right ] \\
    &\quad = \int \E\left [ q_j^{\circ}(Z,a,c)\mid A=a,W=w,U=u,C_j=c \right ]\mathrm{d}F(u|a,w,c) \\
    &\quad = \int \E\left [ q_j^{\circ}(Z,a,c)\mid A=a,U=u,C_j=c \right ]\mathrm{d}F(u|a,w,c) \\
    &\quad = \int \frac{g_{j,\delta}(a|u,c)}{f(a|u,c)}\mathrm{d}F(u|a,w,c) \\
    &\quad = \frac{1}{f(a|w,c)}\int \frac{g_{j,\delta}(a|u,c)}{f(a|u,c)} f(a|u,c)\mathrm{d}F(u|w,c) \\
    &\quad = \frac{1}{f(a|w,c)}\int g_{j,\delta}(a|u,c)\mathrm{d}F(u|w,c)
     = \frac{g_{j,\delta}(a|w,c)}{f(a|w,c)}.
\end{align*}
Here, the first equality follows by iterated expectation, the second equality uses $W\indep Z\mid A, U, C_j$ induced by Assumption~\ref{asm: proxies}(ii), the third equality substitutes the latent treatment bridge equation~\eqref{eq: latent treatment bridge}, the fourth equality applies Bayes' rule as given above, and the last equality uses $W\indep A_{\delta}\mid U, C_j$. Assumption~\ref{asm: support} justifies the cancellation in the fifth equality, since the ratio $\frac{g_{j,\delta}(a|u,c)}{f(a|u,c)}$ is set to zero wherever both densities vanish. Therefore, $q_j^{\circ}$ satisfies the observed treatment bridge equation~\eqref{eq: observed treatment bridge}.

\subsection*{Proof of Lemma~\ref{lem: exact bias}}

Let $h_j$ satisfy the observed outcome bridge equation~\eqref{eq: observed outcome bridge} and $q_j$ satisfy the observed treatment bridge equation~\eqref{eq: observed treatment bridge}. For any square-integrable function $h_j^{\dagger}(W,A,C_j)$, we have that
\begin{align}
    \E\left [ \mathcal K_{\delta}h_j^{\dagger}(\cO) \right ]
    &= \E\left [ \int h_j^{\dagger}(W,a,C_j)K_{\delta}(a|A,X) \mathrm{d}a \right ] \notag \\
    &= \E\left [ \E\left( h_j^{\dagger}(W,A_{\delta},C_j) \big| W,A,C_j \right) \right ] \notag \\
    &= \E\left [ h_j^{\dagger}(W,A_{\delta},C_j) \right ] \notag \\
    &= \int\int h_j^{\dagger}(w,a,c)g_{j,\delta}(a|w,c)\mathrm{d}a\mathrm{d}F(w,c) \notag \\
    &= \E\left [ h_j^{\dagger}(W,A,C_j)\frac{g_{j,\delta}(A|W,C_j)}{f(A|W,C_j)} \right ] \notag \\
    &= \E\left \{ h_j^{\dagger}(W,A,C_j)\E\left [ q_j(Z,A,C_j)\mid W,A,C_j \right ] \right \} \notag \\
    &= \E\left [ h_j^{\dagger}(W,A,C_j)q_j(Z,A,C_j) \right ],
  \label{eq: appendix adjoint identity}
\end{align}
where the second equality uses the fact that $A_{\delta}$ is a random draw from $K_{\delta}(\cdot|A, X)$, the fifth equality changes the integration law from the intervention treatment to the natural treatment using the conditional absolute continuity within strata of $W, C_j$ established in the proof of Lemma~\ref{lem: latent observed bridges}(ii), and the sixth equality substitutes~\eqref{eq: observed treatment bridge}. Similarly, for any square-integrable function $q_j^{\dagger}(Z, A, C_j)$ the observed outcome bridge equation~\eqref{eq: observed outcome bridge} gives
\begin{equation}
    \E\left [ q_j^{\dagger}(Z,A,C_j)\{Y-h_j(W,A,C_j)\} \right ]
    = \E\left \{ q_j^{\dagger}(Z,A,C_j)\E\left [ Y-h_j(W,A,C_j)\mid Z,A,C_j \right ] \right \}=0.
  \label{eq: appendix observed residual}
\end{equation}

Within the next display, we suppress the arguments $(W, A, C_j)$ for $h_j$ and $h_j^{\dagger}$, and suppress $(Z,A,C_j)$ for $q_j$ and $q_j^{\dagger}$. In terms of the expression of the score $\phi_{j,\delta}$ in~\eqref{eq: score}, it follows that
\begin{align*}
    &\E\left [ \phi_{j,\delta}(\cO;h_j,q_j)-\phi_{j,\delta}(\cO;h_j^{\dagger},q_j^{\dagger}) \right ] \\
    =& \E\left [ \mathcal K_{\delta}(h_j-h_j^{\dagger})(\cO) + (Y-h_j) q_j - (Y-h_j^{\dagger}) q_j^{\dagger} \right ] \\
    =& \E\left [ \mathcal K_{\delta}(h_j-h_j^{\dagger})(\cO) + (Y-h_j)(q_j-q_j^{\dagger}) - (h_j-h_j^{\dagger}) q_j^{\dagger} \right ] \\
    =& \E\left [ (h_j-h_j^{\dagger}) q_j - (h_j-h_j^{\dagger}) q_j^{\dagger} \right ] \\
    =& \E\left [ \{h_j(W,A,C_j)-h_j^{\dagger}(W,A,C_j)\}\{q_j(Z,A,C_j)-q_j^{\dagger}(Z,A,C_j)\} \right ],
\end{align*}
where the third equality is implied by \eqref{eq: appendix adjoint identity} and \eqref{eq: appendix observed residual}.

\subsection*{Proof of Theorem~\ref{thm-id}}

\noindent\textit{Identification of $\psi(\delta)$.}
Here and below, lower-case $u,x$ in a conditioning set stand for $U=u, X=x$. 
Note that
\begin{align}
    \E\left [ Y(a)\mid A_{\delta}=a,u,x \right ] =& \E\left \{ \E\left [ Y(a)\mid A, A_{\delta}=a,u,x \right ] \mid A_{\delta}=a,u,x \right \} \notag \\
    =& \E\left \{ \E\left [ Y(a)\mid A, u,x \right ] \mid A_{\delta}=a,u,x \right \} \notag \\
    =& \E\left \{ \E\left [ Y(a)\mid u,x \right ] \mid A_{\delta}=a,u,x \right \} \notag \\
    =& E\left [ Y(a)\mid u,x \right ], \label{eq: appendix exchangeability A_delta} 
\end{align}
where the second equality is because $A_{\delta}$ is a random draw from $K_{\delta}(\cdot|A, X)$, and the third equality is implied by the latent mean exchangeability in Assumption~\ref{asm: exchangeability}.

Starting with the counterfactual mean $\psi(\delta)=\E[Y(A_{\delta},M(A_{\delta}))]$, we have that
\begin{align}
    \psi(\delta)
    &= \E\left [ Y(A_{\delta}) \right ] \notag \\
    &= \int \E\left [ Y(A_{\delta})\mid A_{\delta}=a,u,x \right ]g_{\psi,\delta}(a|u,x)\mathrm{d}a\mathrm{d}F(u,x) \notag \\
    &= \int \E\left [ Y(a)\mid A_{\delta}=a,u,x \right ]g_{\psi,\delta}(a|u,x)\mathrm{d}a\mathrm{d}F(u,x) \notag \\
    &= \int \E\left [ Y(a)\mid u,x \right ]g_{\psi,\delta}(a|u,x)\mathrm{d}a\mathrm{d}F(u,x) \notag \\
    &= \int \E\left [ Y(a)\mid A=a,u,x \right ]g_{\psi,\delta}(a|u,x)\mathrm{d}a\mathrm{d}F(u,x) \notag \\
    &= \int \E\left [ Y\mid A=a,u,x \right ]g_{\psi,\delta}(a|u,x)\mathrm{d}a\mathrm{d}F(u,x),
  \label{eq: appendix latent identification}
\end{align}
where the first equality uses $Y(a)=Y(a, M(a))$, and the fourth equality is implied by \eqref{eq: appendix exchangeability A_delta}, the fifth equality follows from the latent mean exchangeability from Assumption~\ref{asm: exchangeability}, and the last equality sign uses consistency $Y(A)=Y$ from Assumption~\ref{asm: exchangeability}. In these last two equalities, Assumption~\ref{asm: support} permits the conditional expectations given $A=a, U=u, X=x$ to be well-defined as long as $g_{\psi,\delta}(a|u,x)$ is nonzero.

We begin by identifying $\psi(\delta)$ under Assumption~\ref{asm: bridges}(i).

\noindent\textit{Under Assumption~\ref{asm: bridges}(i).}
Let $h_{\psi}^{\circ}$ be a latent outcome bridge satisfying \eqref{eq: latent outcome bridge}. Substituting~\eqref{eq: latent outcome bridge} into~\eqref{eq: appendix latent identification} gives
\begin{align*}
    \psi(\delta)
    &= \int \E\left [ h_{\psi}^{\circ}(W,a,x)\mid A=a,u,x \right ]g_{\psi,\delta}(a|u,x)\mathrm{d}a\mathrm{d}F(u,x) \\
    &= \int \E\left [ h_{\psi}^{\circ}(W,a,x)\mid u,x \right ]g_{\psi,\delta}(a|u,x)\mathrm{d}a\mathrm{d}F(u,x) \\
    &= \int \E\left [ h_{\psi}^{\circ}(W,a,x)\mid A_{\delta}=a,u,x \right ]g_{\psi,\delta}(a|u,x)\mathrm{d}a\mathrm{d}F(u,x) \\
    &= \E\left [ h_{\psi}^{\circ}(W,A_{\delta},X) \right ],
\end{align*}
where the second equality uses $W\indep A\mid U,X$ from Assumption~\ref{asm: proxies}(ii), the third equality uses $W\indep A_{\delta}\mid U, X$ as established in the proof of Lemma~\ref{lem: latent observed bridges}(ii), and the last equality integrates over the joint distribution of $A_{\delta}, U, X$.

Then, for any observed treatment bridge $q_{\psi}$ that satisfies \eqref{eq: observed treatment bridge}, it follows that
\begin{align*}
    \psi(\delta)
    &= \E\left [ h_{\psi}^{\circ}(W,A_{\delta},X) \right ] \\
    &= \E\left [ h_{\psi}^{\circ}(W,A,X)q_{\psi}(Z,A,X) \right ] \\
    &= \E\left \{ q_{\psi}(Z,A,X)\E\left [ h_{\psi}^{\circ}(W,A,X)\mid Z,A,X \right ] \right \} \\
    &= \E\left [ q_{\psi}(Z,A,X)\E(Y\mid Z,A,X) \right ] \\
    &= \E\left [ Yq_{\psi}(Z,A,X) \right ],
\end{align*}
where the second equality uses the treatment bridge identity~\eqref{eq: appendix adjoint identity}, and the fourth equality follows from the fact that $h_{\psi}^{\circ}$ satisfies the observed outcome bridge equation~\eqref{eq: observed outcome bridge} by Lemma~\ref{lem: latent observed bridges}(i). Next, on the basis of $\psi(\delta) = \E\left [ Yq_{\psi}(Z,A,X) \right ]$, as long as there exists an observed outcome bridge $h_{\psi}$ satisfying \eqref{eq: observed outcome bridge}, we obtain that
\begin{align*}
    \psi(\delta) =& \E\left [ Yq_{\psi}(Z,A,X) \right ] = E\left [ q_{\psi}(Z,A,X)\E(Y\mid Z,A,X) \right ] = E\left [ q_{\psi}(Z,A,X)\E(h_{\psi}(W,A,X)\mid Z,A,X) \right ] \\
    =& \E\left [ h_{\psi}(W,A,X)q_{\psi}(Z,A,X) \right ] \\
    =& \E\left [ \mathcal K_{\delta}h_{\psi}(\cO) \right ],
\end{align*}
where the last equality uses \eqref{eq: appendix adjoint identity}.

Hence, we have proved $\psi(\delta) = \E\left [ Yq_{\psi}(Z,A,X) \right ] = \E\left [ \mathcal K_{\delta}h_{\psi}(\cO) \right ]$ under Assumption~\ref{asm: bridges}(i). Next, we replace Assumption~\ref{asm: bridges}(i) with Assumption~\ref{asm: bridges}(ii) and prove the same result.

\noindent\textit{Under Assumption~\ref{asm: bridges}(ii).}
Let $q_{\psi}^{\circ}$ be a latent treatment bridge that satisfies \eqref{eq: latent treatment bridge}. Starting again from~\eqref{eq: appendix latent identification}, we obtain
\begin{align*}
    \psi(\delta)
    &= \int \E\left [ Y\mid A=a,u,x \right ]\frac{g_{\psi,\delta}(a|u,x)}{f(a|u,x)}
              f(a|u,x)\mathrm{d}a\mathrm{d}F(u,x) \\
    &= \E\left [ \E(Y\mid A,U,X)\frac{g_{\psi,\delta}(A|U,X)}{f(A|U,X)} \right ] \\
    &= \E\left \{ \E(Y\mid A,U,X)\E\left [ q_{\psi}^{\circ}(Z,A,X)\mid A,U,X \right ] \right \} \\
    &= \E\left \{ \E\left [ Yq_{\psi}^{\circ}(Z,A,X)\mid A,U,X \right ] \right \} \\
     &= \E\left [ Yq_{\psi}^{\circ}(Z,A,X) \right ],
\end{align*}
where the first equality uses Assumption~\ref{asm: support} to express the integral under the natural treatment law, the second equality rewrites it as an expectation over $A, U, X$, the third equality substitutes the latent treatment bridge equation~\eqref{eq: latent treatment bridge}, and the fourth equality uses $Y\indep Z\mid A, U, X$ in Assumption~\ref{asm: proxies}(i).

Then, for any observed outcome bridge $h_{\psi}$ that satisfies \eqref{eq: observed outcome bridge}, it follows that
\begin{align*}
    \psi(\delta)
    &= \E\left [ Yq_{\psi}^{\circ}(Z,A,X) \right ] \\
     &= \E\left [ h_{\psi}(W,A,X)q_{\psi}^{\circ}(Z,A,X) \right ] \\
    &= \E\left [ \mathcal K_{\delta}h_{\psi}(\cO) \right ],
\end{align*}
where the second equality follows from the observed outcome bridge identity~\eqref{eq: appendix observed residual}, and the third equality uses~\eqref{eq: appendix adjoint identity} because $q_{\psi}^{\circ}$ satisfies the observed treatment bridge equation~\eqref{eq: observed treatment bridge} by Lemma~\ref{lem: latent observed bridges}(ii). Next, in terms of $\psi(\delta) = \E\left [ \mathcal K_{\delta}h_{\psi}(\cO) \right ]$, as long as there exists an observed treatment bridge $q_{\psi}$ satisfying \eqref{eq: observed treatment bridge}, we additionally have
\begin{align*}
    \psi(\delta)
    &= \E\left [ \mathcal K_{\delta}h_{\psi}(\cO) \right ] \\
    &= \E\left [ h_{\psi}(W,A,X)q_{\psi}(Z,A,X) \right ] \\
    &= \E\left [ Yq_{\psi}(Z,A,X) \right ],
\end{align*}
where the second equality is implied by \eqref{eq: appendix adjoint identity}, and the third equality is due to \eqref{eq: appendix observed residual}.

In summary, we have obtained that $\psi(\delta) = \E\left [ Yq_{\psi}(Z,A,X) \right ] = \E\left [ \mathcal K_{\delta}h_{\psi}(\cO) \right ]$ under either Assumption~\ref{asm: bridges}(i) or Assumption~\ref{asm: bridges}(ii). We leave the proof of the doubly robust representation at the end of Section~\ref{app: inference proofs}.

Now, we consider the identification of $\theta(\delta)$.

\noindent\textit{Identification of $\theta(\delta)$.}
Note that
\begin{align}
    \E\left [ Y(a,m)\mid A_{\delta}=a,M=m,u,x \right ] =& \E\left \{ \E\left [ Y(a,m)\mid A, A_{\delta}=a,M=m,u,x \right ] \mid A_{\delta}=a,M=m,u,x \right \} \notag \\
    =& \E\left \{ \E\left [ Y(a,m)\mid A,M=m, u,x \right ] \mid A_{\delta}=a,M=m,u,x \right \} \notag \\
    =& \E\left \{ \E\left [ Y(a,m)\mid M=m,u,x \right ] \mid A_{\delta}=a,M=m,u,x \right \} \notag \\
    =& E\left [ Y(a,m)\mid M=m,u,x \right ], \label{eq: appendix exchangeability A_delta M} 
\end{align}
where the second equality is because $A_{\delta}$ is randomly drawn from $K_{\delta}(\cdot|A, X)$, and the third equality is implied by the latent mean exchangeability in Assumption~\ref{asm: exchangeability}.

Starting with $\theta(\delta)=\E[Y(A_{\delta},M)]$, we have that
\begin{align}
    \theta(\delta)
    &= \int \E\left [Y(A_{\delta},M)\mid A_{\delta}=a,M=m,u,x\right ] g_{\theta,\delta}(a|u,m,x)\mathrm{d}a\mathrm{d}F(m,u,x) \notag \\
    &= \int \E\left [Y(a,m)\mid A_{\delta}=a,M=m,u,x\right ] g_{\theta,\delta}(a|u,m,x)\mathrm{d}a\mathrm{d}F(m,u,x) \notag \\
    &= \int \E\left [Y(a,m)\mid M=m,u,x\right ] g_{\theta,\delta}(a|u,m,x)\mathrm{d}a\mathrm{d}F(m,u,x) \notag \\
    &= \int \E\left [Y(a,m)\mid A=a,M=m,u,x\right ] g_{\theta,\delta}(a|u,m,x)\mathrm{d}a\mathrm{d}F(m,u,x) \notag \\
    &= \int \E\left [Y\mid A=a,M=m,u,x\right ] g_{\theta,\delta}(a|u,m,x)\mathrm{d}a\mathrm{d}F(m,u,x).
  \label{eq: appendix mediation identification}
\end{align}
Here, the first equality integrates over the natural law of $M, U, X$ and the induced law of $A_{\delta}$ within each stratum. The third equality is implied by \eqref{eq: appendix exchangeability A_delta M}. The fourth equality uses the latent mean exchangeability in Assumption~\ref{asm: exchangeability}, and the last equality follows from consistency $Y=Y(A, M)$ from Assumption~\ref{asm: exchangeability}. As in~\eqref{eq: appendix latent identification}, Assumption~\ref{asm: support} ensures that the expectations conditioning on $A=a, M=m, u, x$ are well-defined whenever $g_{\theta,\delta}(a|u,m,x)$ is nonzero.

We begin by identifying $\theta(\delta)$ under Assumption~\ref{asm: bridges}(i).

\noindent\textit{Under Assumption~\ref{asm: bridges}(i).}
Let $h_{\theta}^{\circ}$ be a latent outcome bridge satisfying \eqref{eq: latent outcome bridge}. Applying~\eqref{eq: latent outcome bridge} to~\eqref{eq: appendix mediation identification} yields
\begin{align*}
    \theta(\delta)
    &= \int \E\left [h_{\theta}^{\circ}(W,a,m,x)\mid A=a,M=m,u,x\right ] 
    g_{\theta,\delta}(a|u,m,x)\mathrm{d}a\mathrm{d}F(m,u,x) \\
    &= \int \E\left [h_{\theta}^{\circ}(W,a,m,x)\mid M=m,u,x\right ]
    g_{\theta,\delta}(a|u,m,x)\mathrm{d}a\mathrm{d}F(m,u,x) \\
    &= \int \E\left [h_{\theta}^{\circ}(W,a,m,x)\mid A_{\delta}=a,M=m,u,x\right ]
    g_{\theta,\delta}(a|u,m,x)\mathrm{d}a\mathrm{d}F(m,u,x) \\
    &= \E\left [ h_{\theta}^{\circ}(W,A_{\delta},M,X) \right ].
\end{align*}
Here, the second equality uses $W\indep A\mid M,U,X$ from Assumption~\ref{asm: proxies}(ii). For the third equality, the proof of Lemma~\ref{lem: latent observed bridges}(ii) gives $W\indep A_{\delta}\mid M, U, X$.

By Lemma~\ref{lem: latent observed bridges}(i), the latent $h_{\theta}^{\circ}$ also satisfies the observed outcome bridge equation~\eqref{eq: observed outcome bridge}. Then, for any observed treatment bridge $q_{\theta}$ that satisfies \eqref{eq: observed treatment bridge}, it follows that
\begin{align*}
    \theta(\delta)
    &= \E\left [ h_{\theta}^{\circ}(W,A_{\delta},M,X) \right ] \\
     &= \E\left [ h_{\theta}^{\circ}(W,A,M,X)q_{\theta}(Z,A,M,X) \right ] \\
    &= \E\left \{ q_{\theta}(Z,A,M,X)\E\left [h_{\theta}^{\circ}(W,A,M,X)\mid Z,A,M,X\right ] \right \} \\
    &= \E\left [ q_{\theta}(Z,A,M,X)\E(Y\mid Z,A,M,X) \right ] \\
     &= \E\left [ Yq_{\theta}(Z,A,M,X) \right ],
\end{align*}
where the second equality uses~\eqref{eq: appendix adjoint identity} with $C_j=(M, X)$, and the fourth equality substitutes~\eqref{eq: observed outcome bridge}. Next, on the basis of $\theta(\delta) = \E\left [ Yq_{\theta}(Z,A,M,X) \right ]$, as long as there exists an observed outcome bridge $h_{\theta}$ satisfying \eqref{eq: observed outcome bridge}, we have that
\begin{align*}
    \theta(\delta) &= \E\left [ Yq_{\theta}(Z,A,M,X) \right ] \\
    &= \E\left [ h_{\theta}(W,A,M,X)q_{\theta}(Z,A,M,X) \right ] \\
    &= \E\left [ \mathcal K_{\delta}h_{\theta}(\cO) \right ],
\end{align*}
where the second equality is due to \eqref{eq: appendix observed residual}, and the third equality is implied by \eqref{eq: appendix adjoint identity}.

In summary, we have proved $\theta(\delta) = \E\left [ Yq_{\theta}(Z,A,M,X) \right ] = \E\left [ \mathcal K_{\delta}h_{\theta}(\cO) \right ]$ under Assumption~\ref{asm: bridges}(i). We leave the proof of the doubly robust representation to the end of Section~\ref{app: inference proofs}.

Now, we replace Assumption~\ref{asm: bridges}(i) by Assumption~\ref{asm: bridges}(ii) and consider the identification of $\theta(\delta)$.

\noindent\textit{Under Assumption~\ref{asm: bridges}(ii).}
Let $q_{\theta}^{\circ}$ be a latent treatment bridge that satisfies \eqref{eq: latent treatment bridge}. Changing the measure in~\eqref{eq: appendix mediation identification} within strata of $M,U,X$ gives
\begin{align*}
    \theta(\delta)
    &= \int \E\left [ Y\mid A=a,M=m,u,x \right ]\frac{g_{\theta,\delta}(a|u,m,x)}{f(a|u,m,x)} f(a|u,m,x)\mathrm{d}a\mathrm{d}F(m,u,x) \\
    &= \E\left [ \E(Y\mid A,M,U,X)\frac{g_{\theta,\delta}(A|U,M,X)}{f(A|U,M,X)} \right ] \\
    &= \E\left \{ \E(Y\mid A,M,U,X)\E\left [ q_{\theta}^{\circ}(Z,A,M,X)\mid A,M,U,X \right ] \right \} \\
    &= \E\left \{ \E\left [ Yq_{\theta}^{\circ}(Z,A,M,X)\mid A,M,U,X \right ] \right \} \\
     &= \E\left [ Yq_{\theta}^{\circ}(Z,A,M,X) \right ],
\end{align*}
where the first equality relies on the conditional absolute continuity in Assumption~\ref{asm: support}, the third equality applies~\eqref{eq: latent treatment bridge} with $C_{\theta}=(M, X)$, and the fourth equality is implied by $Y\indep Z\mid A, M, U, X$ in Assumption~\ref{asm: proxies}(i).

Then, for any observed outcome bridge $h_{\theta}$ satisfying \eqref{eq: observed outcome bridge}, it follows that
\begin{align*}
    \theta(\delta)
    &= \E\left [ Yq_{\theta}^{\circ}(Z,A,M,X) \right ] \\
     &= \E\left [ h_{\theta}(W,A,M,X)q_{\theta}^{\circ}(Z,A,M,X) \right ] \\
     &= \E\left [ \mathcal K_{\delta}h_{\theta}(\cO) \right ],
\end{align*}
where the second equality uses~\eqref{eq: appendix observed residual}, and the third equality uses~\eqref{eq: appendix adjoint identity} with $q_j=q_{\theta}^{\circ}$ and $C_j=(M,X)$ together with the fact that $q_{\theta}^{\circ}$ also satisfies the observed treatment bridge equation~\eqref{eq: observed treatment bridge} by Lemma~\ref{lem: latent observed bridges}(ii). Next, in terms of $\theta(\delta) = \E\left [ \mathcal K_{\delta}h_{\theta}(\cO) \right ]$, as long as there exists an observed treatment bridge $q_{\theta}$ that satisfies \eqref{eq: observed treatment bridge}, we obtain
\begin{align*}
    \theta(\delta) =& \E\left [ \mathcal K_{\delta}h_{\theta}(\cO) \right ] \\
    =& \E\left [ h_{\theta}(W,A,M,X)q_{\theta}(Z,A,M,X) \right ] \\
    =& \E\left [ Yq_{\theta}(Z,A,M,X) \right ],
\end{align*}
where the second equality follows from \eqref{eq: appendix adjoint identity}, and the third equality is implied by \eqref{eq: appendix observed residual}.

Hence, we obtain that $\theta(\delta) = \E\left [ \mathcal K_{\delta}h_{\theta}(\cO) \right ] = \E\left [ Yq_{\theta}(Z,A,M,X) \right ]$ under Assumption~\ref{asm: bridges}(ii).

\noindent\textit{Doubly robust representation.}
For each $j\in\{\psi,\theta\}$ and any pair of observed bridges $h_j$ and $q_j$ that satisfy \eqref{eq: observed outcome bridge} and \eqref{eq: observed treatment bridge}, we have just shown that $\eta_j = \E[\mathcal K_{\delta}h_j(\cO)] = \E\left [ Yq_j(Z,A,C_j) \right ]$ under Assumptions~\ref{asm: exchangeability}-\ref{asm: bridges}. Note that \eqref{eq: appendix observed residual} gives $\E[q_j(Z,A,C_j)\{Y-h_j(W,A,C_j)\}]=0$, it follows that $$\eta_j = \E[\phi_{j,\delta}(\cO;h_j,q_j)].$$ 

Next, suppose that $h_j^{\dagger}$ solves~\eqref{eq: observed outcome bridge} and $q_j^{\dagger}$ is any square-integrable function. In Lemma~\ref{lem: exact bias}, take $h_j=h_j^{\dagger}$, then \eqref{eq: exact bias} induces
$$\E[\phi_{j,\delta}(\cO;h_j^{\dagger},q_j^{\dagger})] = \E[\phi_{j,\delta}(\cO;h_j,q_j)] = \eta_j.$$

Instead, suppose that $q_j^{\dagger}$ solves \eqref{eq: observed treatment bridge} and $h_j^{\dagger}$ is any square-integrable function. In Lemma~\ref{lem: exact bias}, take $q_j=q_j^{\dagger}$, then \eqref{eq: exact bias} induces
$$\E[\phi_{j,\delta}(\cO;h_j^{\dagger},q_j^{\dagger})] = \E[\phi_{j,\delta}(\cO;h_j,q_j)] = \eta_j.$$

Therefore, \eqref{eq: identification} is proved.

\section{Proof of Theorem~\ref{thm-EIF}}

Fix $j\in\{\psi,\theta\}$ and $\delta$, and write $P$ for the true observed-data law.
Let $\{P_t:|t|<\epsilon\}$ be a regular dominated parametric submodel of $\cM_{sp}$ through $P_0=P$, with the score function $S(\cO) = \frac{\partial \log{f_t(\cO)}}{\partial t}|_{t=0}$ at $t=0$.
Write $\E_t$ for expectation under $P_t$ and $\E$ for expectation under $P$.
Let $h_{j,t}$ be the selected observed outcome bridge that satisfies \eqref{eq: observed outcome bridge} at $P_t$, with $h_{j,0}=h_j$ and pathwise derivative $\dot h_j = \frac{\partial h_{j,t}}{\partial t}|_{t=0}$ at $t=0$.
Along this submodel of $\cM_{sp}$, the estimand is $\eta_{j,t} = \E_t[\mathcal K_\delta h_{j,t}(\cO)]$.
At $t=0$, Theorem~\ref{thm-id} gives $\eta_{j,0}=\eta_j$.
In what follows, $q_j$ denotes a solution of the observed treatment bridge equation~\eqref{eq: observed treatment bridge} at $P$.

To obtain an influence function of estimating $\eta_j$, we seek a mean-zero, square-integrable function $D_{j,\delta}$ such that $\left.\frac{\partial\eta_{j,t}}{\partial t}\right|_{t=0} = \E[D_{j,\delta}(\cO)S(\cO)]$ \citep{tsiatis2006semiparametric}.
Since the considered policy kernel is fixed along the submodel, differentiating $\eta_{j,t}$ gives
\begin{align}
   \left.\frac{\partial\eta_{j,t}}{\partial t}\right|_{t=0} &= \left.\frac{\partial}{\partial t} \E_t[\mathcal K_\delta h_{j,t}(\cO)] \right|_{t=0} \notag \\
   &= \E\!\left[ \mathcal K_\delta h_j(\cO) S(\cO) \right] + \E[\mathcal K_\delta\dot h_j(\cO)] \notag \\
   &= \E\!\left[\{\mathcal K_\delta h_j(\cO)-\eta_j\}S(\cO)\right] + \E[\mathcal K_\delta\dot h_j(\cO)].
 \label{eq:supp-eif-policy-derivative}
\end{align}
Here, differentiating the law of $\cO$ gives the first term, where we have
used $\E[S(\cO)]=0$. Differentiating the selected bridge under the fixed
policy kernel gives the second term. Both steps use the stated interchange
conditions.

To evaluate the second term, consider the observed outcome bridge equation~\eqref{eq: observed outcome bridge} under $P_t$. For every bounded measurable function $\ell(Z,A,C_j)$, this equation gives
$$\E_t[\ell(Z,A,C_j)\{Y-h_{j,t}(W,A,C_j)\}]=0.$$
Differentiating both sides at $t=0$ yields
$$
 0=\E[\ell(Z,A,C_j)\{Y-h_j(W,A,C_j)\}S(\cO)] - \E[\ell(Z,A,C_j)\dot h_j(W,A,C_j)].
$$
Since the equality holds for every such $\ell$, conditioning on $(Z,A,C_j)$ gives
\begin{equation}
   \E[\dot h_j(W,A,C_j)\mid Z,A,C_j]
   =\E[\{Y-h_j(W,A,C_j)\}S(\cO)\mid Z,A,C_j]
   \qquad P\text{-almost surely}.
 \label{eq:supp-eif-bridge-derivative}
\end{equation}
Here, the left-hand side averages the derivative of the observed outcome bridge under the true law.
The change of law in the left-hand side has already been accounted for by the score function on the right-hand side.

Next, for any function $b(W, A, C_j)$ for which the following expectations exist, it follows from \eqref{eq: appendix adjoint identity} that a solution $q_j$ to the observed treatment bridge equation~\eqref{eq: observed treatment bridge} induces
\begin{align}
   \E[\mathcal K_\delta b(\cO)] &= \E[q_j(Z,A,C_j)b(W,A,C_j)] \notag \\
   &= \E[q_j(Z,A,C_j)(T_j b)(Z,A,C_j)].
 \label{eq:supp-eif-policy-bridge}
\end{align}

Applying \eqref{eq:supp-eif-policy-bridge} to $\dot h_j$ and substituting \eqref{eq:supp-eif-bridge-derivative}, we obtain that
\begin{align*}
   \E[\mathcal K_\delta\dot h_j(\cO)] &= \E[q_j(Z,A,C_j)(T_j\dot h_j)(Z,A,C_j)] \\
   &=\E\!\left[q_j(Z,A,C_j)\, \E\{\{Y-h_j(W,A,C_j)\}S(\cO)\mid Z,A,C_j\}\right]\\
   &=\E[q_j(Z,A,C_j)\{Y-h_j(W,A,C_j)\}S(\cO)].
\end{align*}
Hence, it follows from \eqref{eq:supp-eif-policy-derivative} that
$$
 \left.\frac{\partial\eta_{j,t}}{\partial t}\right|_{t=0} = \E\!\left[ \big\{\mathcal K_\delta h_j(\cO) + q_j(Z,A,C_j)[Y-h_j(W,A,C_j)]-\eta_j\big\}S(\cO) \right].
$$
The expression in braces has mean zero because $\E[\mathcal K_\delta h_j(\cO)]=\eta_j$ and $\E[Y-h_j(W,A,C_j)\mid Z,A,C_j]=0$. It is square-integrable by the moment condition. As the submodel is arbitrary, this proves that $D_{j,\delta}(\cO)$ in \eqref{eq: IF} is an influence function for estimating $\eta_j$ under the model $\cM_{sp}$ for each $j\in\{\psi,\theta\}$.

To show that $D_{j,\delta}(\cO)$ is also the efficient influence function, we consider the tangent space at the submodel in question. The tangent space under $\cM_{sp}$ is induced by the restriction~\eqref{eq:supp-eif-bridge-derivative} on score functions, which follows from the pathwise derivative of the observed outcome bridge equation~\eqref{eq: observed outcome bridge}. Specifically, the tangent space consists of score functions $S(\cO) \in L_2(\cO)$ with zero mean that satisfy
\begin{align*}
    \E[\{Y-h_j(W,A,C_j)\}S(\cO)\mid Z,A,C_j] \in cl(\mathcal{R}(T_j)),
\end{align*}
where $\mathcal{R}(\cdot)$ represents the range space of an operator, and $cl(\cdot)$ denotes the closure of a space. Note that $\mathcal{R}(T_j) = L_2(Z,A,C_j)$ under Assumption~\ref{asm: regularity}, then the tangent space equals $L_2(\cO)$ with zero mean and hence $D_{j,\delta}(\cO)$ belongs to the tangent space. Therefore, $D_{j,\delta}(\cO)$ is the efficient influence function for $\eta_j$ in model $\cM_{sp}$ when Assumption~\ref{asm: regularity} and uniqueness of bridge functions hold, and the corresponding efficiency bound is $\E[D_{j,\delta}^2(\cO)]$.

\subsection{Proof of Corollary~\ref{cor: effect IF}}

Consider a regular dominated submodel of the same joint model, with score function $S$. Since $\mu_t=\E_t(Y)$, the stated differentiation conditions and $\E(S)=0$ give
\begin{equation*}
    \left.\frac{\partial\mu_t}{\partial t}\right|_{t=0}=\E(YS)=\E[(Y-\mu)S]=\E(D_\mu S).
\end{equation*}
Note that the three effects are linear contrasts of $\eta_\psi$, $\eta_\theta$, and $\mu$. Applying Theorem~\ref{thm-EIF} to their derivatives gives
\begin{align*}
    \left.\frac{\partial PIIE_t(\delta)}{\partial t}\right|_{t=0}
    &= \left.\frac{\partial(\eta_{\psi,t}-\eta_{\theta,t})}{\partial t}\right|_{t=0}=\E[(D_{\psi,\delta}-D_{\theta,\delta})S], \\
    \left.\frac{\partial PIDE_t(\delta)}{\partial t}\right|_{t=0}
    &= \left.\frac{\partial(\eta_{\theta,t}-\mu_t)}{\partial t}\right|_{t=0}=\E[(D_{\theta,\delta}-D_\mu)S], \\
    \left.\frac{\partial PIE_t(\delta)}{\partial t}\right|_{t=0}
    &= \left.\frac{\partial(\eta_{\psi,t}-\mu_t)}{\partial t}\right|_{t=0}=\E[(D_{\psi,\delta}-D_\mu)S].
\end{align*}
Here, the differences $D_{\psi,\delta}-D_{\theta,\delta}$, $D_{\theta,\delta}-D_\mu$, and $D_{\psi,\delta}-D_\mu$ have mean zero and are square-integrable under the theorem's moment conditions. Thus, these identities establish the influence functions in \eqref{eq: effect IF}.

If Assumption~\ref{asm: regularity} also holds, Theorem~\ref{thm-EIF} shows that $D_{\psi,\delta}$ and $D_{\theta,\delta}$ are respectively the efficient influence functions for $\eta_{\psi}$ and $\eta_{\theta}$. Then, the displayed differences $D_{\psi,\delta}-D_{\theta,\delta}$, $D_{\theta,\delta}-D_\mu$, and $D_{\psi,\delta}-D_\mu$ belong to the tangent space and hence are the efficient influence functions of the three effects, with corresponding efficiency bounds
\begin{equation*}
    \E[(D_{\psi,\delta}-D_{\theta,\delta})^2],\qquad \E[(D_{\theta,\delta}-D_\mu)^2],\qquad \E[(D_{\psi,\delta}-D_\mu)^2],
\end{equation*}
respectively. In particular, these bounds retain the covariance terms between the corresponding counterfactual and observed means.

\section{Proof of Theorem~\ref{thm-DML}}

To show \eqref{eq: joint CLT}, it suffices to show that $\sqrt{n}(\hat{\eta}_j - \eta_j) = \frac{1}{\sqrt{n}} \sum_{i=1}^{n} D_{j,\delta}(\cO_i) + o_p(1)$. We start by analyzing the fold-specific PDML estimator $\hat\eta_j^{(k)} := \frac{1}{n_k}\sum_{i\in\cI_k} \phi_{j,\delta}\left( \cO_i;\hat h_j^{(-k)},\hat q_j^{(-k)} \right)$ for $k\in\{1,\ldots,K\}$. 

Comparing $\hat\eta_j^{(k)}$ with its oracle counterpart $\eta_j^{(k)} := \frac{1}{n_k}\sum_{i\in\cI_k} \phi_{j,\delta} \left( \cO_i; h_j, q_j \right)$ that substitutes the observed outcome bridge $h_j$ satisfying \eqref{eq: observed outcome bridge} and observed treatment bridge $q_j$ satisfying \eqref{eq: observed treatment bridge}, we have that
\begin{align*}
    \sqrt{n_k}\left( \hat\eta_j^{(k)} - \eta_j^{(k)} \right) =& \frac{1}{\sqrt{n_k}} \sum_{i\in\cI_k} \left[ \phi_{j,\delta}\left( \cO_i;\hat h_j^{(-k)},\hat q_j^{(-k)} \right) - \phi_{j,\delta}\left( \cO_i; h_j, q_j \right) \right] \\
    =& \frac{1}{\sqrt{n_k}} \sum_{i\in\cI_k} \left\{ \mathcal K_{\delta}\hat h_j^{(-k)}(\cO) + \hat q_j^{(-k)}(Z,A,C_j)\left [ Y-\hat h_j^{(-k)}(W,A,C_j) \right ] \right\} \\
    &- \frac{1}{\sqrt{n_k}} \sum_{i\in\cI_k} \left\{ \mathcal K_{\delta}h_j(\cO)+q_j(Z,A,C_j)\left [ Y-h_j(W,A,C_j) \right ] \right\} \\
    =& \frac{1}{\sqrt{n_k}} \sum_{i\in\cI_k} \left [ Y_i - h_j \right ] \left [ \hat q_j^{(-k)} - q_j \right ]
    - \frac{1}{\sqrt{n_k}} \sum_{i\in\cI_k} \left [ \hat h_j^{(-k)} - h_j \right ] \left [ \hat q_j^{(-k)} - q_j \right ] \\
    &+ \frac{1}{\sqrt{n_k}} \sum_{i\in\cI_k} \left \{ \mathcal{K}_{\delta}\left( \hat h_j^{(-k)} - h_j \right) - \left [ \hat h_j^{(-k)} - h_j \right ] q_j  \right \},
\end{align*}
where we omit the arguments of $h_j$, $q_j$, $\hat h_j^{(-k)}$, and $\hat q_j^{(-k)}$ in the last equality. Let $\cI^{(-k)} := \left \{ \cO_i \right \}_{i=1}^n \setminus \cI_k$ denote the observed data excluding $\cI_k$. Conditional on $\cI^{(-k)}$, it follows from \eqref{eq: appendix adjoint identity} and \eqref{eq: appendix observed residual} that
\begin{align*}
    &\E\left.\left( \frac{1}{\sqrt{n_k}} \sum_{i\in\cI_k} \left \{ \mathcal{K}_{\delta}(\hat h_j^{(-k)} - h_j) - \left [ \hat h_j^{(-k)} - h_j \right ] q_j  \right \} \right| \cI^{(-k)}  \right) \\
    =& \sqrt{n_k} \E\left.\left( \mathcal{K}_{\delta}(\hat h_j^{(-k)} - h_j) - \left [ \hat h_j^{(-k)} - h_j \right ] q_j \right| \cI^{(-k)}  \right)  = 0, 
\end{align*}
and
\begin{align*}
    \E\left.\left( \frac{1}{\sqrt{n_k}} \sum_{i\in\cI_k} \left [ Y_i - h_j \right ] \left [ \hat q_j^{(-k)} - q_j \right ] \right| \cI^{(-k)}  \right) 
    = \sqrt{n_k} \E\left.\left( \left [ Y - h_j \right ] \left [ \hat q_j^{(-k)} - q_j \right ] \right| \cI^{(-k)}  \right) =& 0.
\end{align*}
Combining these two identities, we obtain
\begin{align}
    \left| \sqrt{n_k}\E\left( \hat\eta_j^{(k)} - \eta_j^{(k)} \big| \cI^{(-k)}  \right) \right|
    =& \left| \E\left.\left( \frac{1}{\sqrt{n_k}} \sum_{i\in\cI_k} \left [ \hat h_j^{(-k)} - h_j \right ] \left [ \hat q_j^{(-k)} - q_j \right ] \right| \cI^{(-k)}  \right) \right| \notag \\
    =& \sqrt{n_k} \left| \E\left.\left( \left [ \hat h_j^{(-k)} - h_j \right ] \left [ \hat q_j^{(-k)} - q_j \right ] \right| \cI^{(-k)}  \right) \right| \notag \\
    \leq& \sqrt{n_k } \left\|\hat h_j^{(-k)}-h_j\right\|_2\left\|\hat q_j^{(-k)}-q_j\right\|_2 \notag \\
    =& o_p(1), \label{eq: app product rate}
\end{align}
where the inequality sign follows from the Cauchy-Schwarz inequality, and the last equality is due to $\left\|\hat h_j^{(-k)}-h_j\right\|_2\left\|\hat q_j^{(-k)}-q_j\right\|_2=o_p\left (\frac{1}{\sqrt{n}}\right )$ from \eqref{eq: rate condition}. Additionally, \eqref{eq: app product rate} can still hold if the product-rate condition in \eqref{eq: rate condition} is replaced by the projected product-rate condition~\eqref{eq: projected rate condition}; notice that the Cauchy-Schwarz inequality induces
\begin{align*}
    \left| \sqrt{n_k}\E\left( \hat\eta_j^{(k)} - \eta_j^{(k)} \big| \cI^{(-k)}  \right) \right|
    =& \sqrt{n_k} \left| \E\left.\left( \left [ \hat h_j^{(-k)} - h_j \right ] \left [ \hat q_j^{(-k)} - q_j \right ] \right| \cI^{(-k)}  \right) \right| \\
    =& \sqrt{n_k} \left| \E\left\{ \left [ \hat h_j^{(-k)} - h_j \right ] \E\left.\left( \left [ \hat q_j^{(-k)} - q_j \right ] \right| W,A,C_j,\cI^{(-k)}  \right) \big| \cI^{(-k)}\right\} \right| \\
    \leq& \sqrt{n_k} \left\|\Delta h_j^{(-k)}\right\|_2\left\|T_j^*\Delta q_j^{(-k)}\right\|_2,
\end{align*}
and 
\begin{align*}
    \left| \sqrt{n_k}\E\left( \hat\eta_j^{(k)} - \eta_j^{(k)} \big| \cI^{(-k)}  \right) \right|
    =& \sqrt{n_k} \left| \E\left.\left( \left [ \hat h_j^{(-k)} - h_j \right ] \left [ \hat q_j^{(-k)} - q_j \right ] \right| \cI^{(-k)}  \right) \right| \\
    =& \sqrt{n_k} \left| \E\left\{ \left [ \hat q_j^{(-k)} - q_j \right ] \E\left.\left( \left [ \hat h_j^{(-k)} - h_j \right ] \right| Z,A,C_j,\cI^{(-k)}  \right) \big| \cI^{(-k)}\right\} \right| \\
    \leq& \sqrt{n_k} \left\|T_j\Delta h_j^{(-k)}\right\|_2\left\|\Delta q_j^{(-k)}\right\|_2.
\end{align*}
Then, the projected product-rate condition~\eqref{eq: projected rate condition} implies
\begin{equation*}
    \left| \sqrt{n_k}\E\left( \hat\eta_j^{(k)} - \eta_j^{(k)} \big| \cI^{(-k)}  \right) \right|
    \leq \min\left \{ \sqrt{n_k} \left\|T_j\Delta h_j^{(-k)}\right\|_2\left\|\Delta q_j^{(-k)}\right\|_2, 
    \sqrt{n_k} \left\|\Delta h_j^{(-k)}\right\|_2\left\|T_j^*\Delta q_j^{(-k)}\right\|_2 \right \} = o_p(1).
\end{equation*}

Next, we define $C_k := \sqrt{n_k}\left( \hat\eta_j^{(k)} - \eta_j^{(k)} \right) - \sqrt{n_k} \E\left( \hat\eta_j^{(k)} - \eta_j^{(k)} \big| \cI^{(-k)} \right)$, and hence $\E(C_k \big| \cI^{(-k)})=0$ for each $k$. Then, it follows from the Chebyshev inequality and the score-convergence condition $\left\|\hat\phi_{j,\delta}^{(-k)}-\phi_{j,\delta}\right\|_2=o_p(1)$ in \eqref{eq: score convergence} that
\begin{align*}
    P\left ( \left | C_k \right | >\epsilon \big| \cI^{(-k)} \right ) 
    \leq& \mathrm{Var}\left ( C_k \big| \cI^{(-k)} \right ) /\epsilon^2 \\
    =& \mathrm{Var}\left.\left ( \frac{1}{\sqrt{n_k}} \sum_{i\in\cI_k} \left[ \phi_{j,\delta}\left( \cO_i;\hat h_j^{(-k)},\hat q_j^{(-k)} \right) - \phi_{j,\delta}\left( \cO_i; h_j, q_j \right) \right] \right| \cI^{(-k)} \right ) /\epsilon^2 \\
    \leq& \E\left.\left( \left[ \phi_{j,\delta}\left( \cO;\hat h_j^{(-k)},\hat q_j^{(-k)} \right) - \phi_{j,\delta}\left( \cO; h_j, q_j \right) \right]^2 \right| \cI^{(-k)} \right ) /\epsilon^2 \\
    =& \left\|\hat\phi_{j,\delta}^{(-k)}-\phi_{j,\delta}\right\|_2^2 /\epsilon^2 =o_p(1).
\end{align*}
Thus, $C_k =o_p(1)$. Then, combined with $\left| \sqrt{n_k}\E\left( \hat\eta_j^{(k)} - \eta_j^{(k)} \big| \cI^{(-k)}  \right) \right| \leq o_p(1)$, we obtain that 
\begin{equation*}
    \sqrt{n_k}\left( \hat\eta_j^{(k)} - \eta_j^{(k)} \right) =o_p(1).
\end{equation*}

Note that $\frac{1}{n} \sum_{k=1}^{K} n_k \hat{\eta}_j^{(k)} = \hat{\eta}_j$ and $\frac{1}{n} \sum_{k=1}^{K} n_k \eta_j^{(k)} = \eta_j + \frac{1}{n} \sum_{i=1}^{n} D_{j,\delta}(\cO_i)$, it follows that for $k\in\{1,\ldots,K\}$,
\begin{align*}
    \hat{\eta}_j - \eta_j - \frac{1}{n} \sum_{i=1}^{n} D_{j,\delta}(\cO_i) = o_p\left( \frac{1}{n} \sum_{k=1}^{K} \sqrt{n_k} \right).
\end{align*}
Since $n_k/n \longrightarrow \pi_k \in (0,1)$, it turns out to be
\begin{align*}
    \sqrt{n}(\hat{\eta}_j - \eta_j) = \frac{1}{\sqrt{n}} \sum_{i=1}^{n} D_{j,\delta}(\cO_i) + o_p(1),
\end{align*}
for each $j\in\{\psi,\theta\}$.

Therefore,
\begin{equation*}
    \sqrt{n}(\hat{\boldsymbol{\eta}}-\boldsymbol{\eta})=\frac{1}{\sqrt{n}}\sum_{i=1}^{n}\boldsymbol{D}_{\delta}(\cO_i)+o_p(1)\stackrel{d}{\longrightarrow}\cN(0,\Sigma_{\delta}),
\end{equation*}
where $\Sigma_{\delta} = \E(\boldsymbol{D}_{\delta}\boldsymbol{D}_{\delta}^{\mathsf T})$.

\subsection{Proof of Proposition~\ref{propo: score convergence}}

Recall that $\phi_{j,\delta}(\cO;h_j,q_j) = \mathcal K_{\delta}h_j(\cO)+q_j(Z,A,C_j)\left [ Y-h_j(W,A,C_j) \right ]$, we observe that
\begin{align*}
    &\hat{\phi}_{j,\delta}^{(-k)}-\phi_{j,\delta} \\
    =& \mathcal K_{\delta}\hat{h}^{(-k)}_j(\cO) + \hat{q}^{(-k)}_j(Z,A,C_j)\left [ Y-\hat{h}^{(-k)}_j(W,A,C_j) \right ] 
    - \mathcal K_{\delta}h_j(\cO) - q_j(Z,A,C_j)\left [ Y-h_j(W,A,C_j) \right ] \\
    =& \mathcal K_{\delta}\hat{h}^{(-k)}_j(\cO) - \mathcal K_{\delta}h_j(\cO) 
    + \left [ \hat{q}^{(-k)}_j(Z,A,C_j) - q_j(Z,A,C_j) \right ] \left [ Y-h_j(W,A,C_j) \right ] \\
    &- \hat{q}^{(-k)}_j(Z,A,C_j) \left [ \hat{h}^{(-k)}_j(W,A,C_j) - h_j(W,A,C_j) \right ].
\end{align*}
Then, the triangle inequality yields
\begin{align*}
    \left \| \hat{\phi}_{j,\delta}^{(-k)}-\phi_{j,\delta} \right \|_2 
    \leq& \left \| \mathcal K_{\delta}\hat{h}^{(-k)}_j(\cO) - \mathcal K_{\delta}h_j(\cO) \right \|_2 
    + \left \| \left [ \hat{q}^{(-k)}_j(Z,A,C_j) - q_j(Z,A,C_j) \right ] \left [ Y-h_j(W,A,C_j) \right ] \right \|_2 \\
    &+ \left \| \hat{q}^{(-k)}_j(Z,A,C_j) \left [ \hat{h}^{(-k)}_j(W,A,C_j) - h_j(W,A,C_j) \right ] \right \|_2
\end{align*}

Note that the norms involving fitted functions are evaluated over an independent observation from the true observed-data law conditional on the training sample, it follows that
\begin{align*}
    \left \| \mathcal K_{\delta}\hat{h}^{(-k)}_j(\cO) - \mathcal K_{\delta}h_j(\cO) \right \|_2^2 
    =& \E\left.\left [ \left\{ \mathcal K_{\delta}\left( \hat{h}^{(-k)}_j - h_j \right)  \right\}^2 \right| \cI^{(-k)} \right ] \\
    =& \E\left.\left [ \left\{ \mathcal \int\left( \hat{h}^{(-k)}_j(W,a,C_j) - h_j(W,a,C_j) \right) K_{\delta}(a|A,X) \mathrm{d}a  \right\}^2 \right| \cI^{(-k)} \right ] \\
    =& \E\left.\left [ \left\{ \mathcal \E\left( \hat{h}^{(-k)}_j(W,A_\delta,C_j) - h_j(W,A_\delta,C_j) \big| W,A,C_j,\cI^{(-k)} \right)  \right\}^2 \right| \cI^{(-k)} \right ] \\
    \leq& \E\left.\left [ \mathcal \E\left( \left\{ \hat{h}^{(-k)}_j(W,A_\delta,C_j) - h_j(W,A_\delta,C_j) \right\}^2 \big| W,A,C_j,\cI^{(-k)} \right) \right| \cI^{(-k)} \right ] \\
    =& \E\left.\left( \left\{ \hat{h}^{(-k)}_j(W,A_\delta,C_j) - h_j(W,A_\delta,C_j) \right\}^2 \right| \cI^{(-k)} \right) \\
    =& \E\left.\left( \left\{ \hat{h}^{(-k)}_j(W,A,C_j) - h_j(W,A,C_j) \right\}^2 \frac{g_{j,\delta}(A|W,C_j)}{f(A|W,C_j)} \right| \cI^{(-k)} \right) \\
    \leq& R_j \left \| \hat{h}^{(-k)}_j - h_j \right \|_2^2
\end{align*}
where the third equality follows from the definition of the stochastic intervention, the first inequality sign is implied by Jensen's inequality, and the last inequality sign is due to $r_{j,\delta} \leq R_j$.

Additionally, we notice that
\begin{align*}
    &\left \| \left [ \hat{q}^{(-k)}_j(Z,A,C_j) - q_j(Z,A,C_j) \right ] \left [ Y-h_j(W,A,C_j) \right ] \right \|_2^2 \\
    =& \E\left.\left \{ \left [ \hat{q}^{(-k)}_j(Z,A,C_j) - q_j(Z,A,C_j) \right ]^2 \left [ Y-h_j(W,A,C_j) \right ]^2 \right| \cI^{(-k)}\right \} \\
    =& \E\left.\left \{ \left [ \hat{q}^{(-k)}_j(Z,A,C_j) - q_j(Z,A,C_j) \right ]^2 \E\left.\left \{ \left [ Y-h_j(W,A,C_j) \right ]^2 \right| Z, A, C_j \right \} \right| \cI^{(-k)} \right \} \\
    \leq& \sigma_j^2 \left \| \hat{q}^{(-k)}_j - q_j \right \|_2^2, 
\end{align*}
where the inequality sign follows from $\E\!\left[\{Y-h_j(W,A,C_j)\}^2\mid Z,A,C_j\right]\leq\sigma_j^2$, and
\begin{align*}
    \left \| \hat{q}^{(-k)}_j(Z,A,C_j) \left [ \hat{h}^{(-k)}_j(W,A,C_j) - h_j(W,A,C_j) \right ] \right \|_2^2 
    \leq \|\hat q_j^{(-k)}\|_\infty^2 \left \| \hat{h}^{(-k)}_j - h_j \right \|_2^2
    \leq Q_j^2 \left \| \hat{h}^{(-k)}_j - h_j \right \|_2^2,
\end{align*}
which is implied by $\|\hat q_j^{(-k)}\|_\infty \leq Q_j$.

Therefore, we combine the above results to obtain \eqref{eq: score continuity} that
\begin{align*}
    \left \| \hat{\phi}_{j,\delta}^{(-k)}-\phi_{j,\delta} \right \|_2
    \leq \left( \sqrt{R_j}+Q_j \right) \left \| \hat{h}^{(-k)}_j - h_j \right \|_2 + \sigma_j \left \| \hat{q}^{(-k)}_j - q_j \right \|_2.
\end{align*}
Then, if $\|\Delta h_j^{(-k)}\|_2=o_p(1)$ and $\|\Delta q_j^{(-k)}\|_2=o_p(1)$, the $L_2$ convergence of the doubly robust score in \eqref{eq: score convergence} holds, i.e., $\| \hat\phi_{j,\delta}^{(-k)}-\phi_{j,\delta} \|_2=o_p(1)$.

\section{Convergence rates for minimax bridge estimators}
\label{app: minimax bridge estimation}

Theorem~\ref{thm: minimax bridge rates} gives convergence rates for the regularized minimax bridge estimators constructed by \eqref{eq: minimax h} and \eqref{eq: minimax q}. Its proof relates two sources of estimation error. On the one hand, ridge regularization introduces error even at the population level. On the other hand, estimating each bridge from a training data fold introduces sampling error. In this section, to simplify notation, we consider a training fold of size $N\asymp n$. For each $j\in\{\psi,\theta\}$, we consider solutions $h_j\in\cH_j$ and $q_j\in\cQ_j$ to the observed outcome and treatment bridge equations~\eqref{eq: observed outcome bridge} and \eqref{eq: observed treatment bridge}, respectively, that satisfy Assumption~\ref{asm: bridge source}.

\subsection{Regularity conditions}
\label{app: bridge rate conditions}

To quantify the error introduced by regularization, we consider the population versions of the minimax criteria in \eqref{eq: minimax h} and \eqref{eq: minimax q}. Maximizing their moment terms over square-integrable test functions gives the squared projected errors $\|T_j(h-h_j)\|_2^2$ and $\|T_j^*(q-q_j)\|_2^2$, respectively. Then, adding an $L_2$ ridge penalty with $\lambda>0$ gives the population ridge approximations
\begin{align*}
    h_{j,\lambda} &= \operatorname*{arg\,min}_{h\in \cH_j} \left\{\|T_j(h-h_j)\|_2^2+\lambda\|h\|_2^2\right\}, \\
    q_{j,\lambda} &= \operatorname*{arg\,min}_{q\in \cQ_j} \left\{\|T_j^*(q-q_j)\|_2^2+\lambda\|q\|_2^2\right\}.
\end{align*}
The corresponding normal equations are
$(T_j^*T_j+\lambda I)h_{j,\lambda}=T_j^*T_jh_j$ and
$(T_jT_j^*+\lambda I)q_{j,\lambda}=T_jT_j^*q_j$. Solving them yields
\begin{equation}
    h_{j,\lambda}=(T_j^*T_j+\lambda I)^{-1}T_j^*T_jh_j,\qquad
    q_{j,\lambda}=(T_jT_j^*+\lambda I)^{-1}T_jT_j^*q_j.
    \label{eq: population ridge bridge}
\end{equation}
To see how Assumption~\ref{asm: bridge source} controls the approximation error, we take the outcome bridge as an example. Subtracting $h_j$ from its ridge
approximation in \eqref{eq: population ridge bridge} and substituting
$h_j=(T_j^*T_j)^{\nu_{h,j}/2}v_{h,j}$ gives
\begin{align*}
    h_{j,\lambda}-h_j
    &= \left\{(T_j^*T_j+\lambda I)^{-1}T_j^*T_j-I\right\}h_j \\
    &= -\lambda(T_j^*T_j+\lambda I)^{-1}
       (T_j^*T_j)^{\nu_{h,j}/2}v_{h,j}.
\end{align*}
Note that ridge regularization shrinks, in terms of the spectral decomposition, most strongly those components of a bridge that have little influence on its conditional moments. Assumption~\ref{asm: bridge source} limits how much of each bridge can lie in these directions. In particular, the source conditions and \citet[Lemma~C.9]{meza2025nested} imply that as $\lambda \downarrow 0$,
$$
    \|h_{j,\lambda}-h_j\|_2
    =O\!\left(\lambda^{\min\{\nu_{h,j}/2,\,1\}}\right),\qquad
    \|q_{j,\lambda}-q_j\|_2
    =O\!\left(\lambda^{\min\{\nu_{q,j}/2,\,1\}}\right).
$$
Thus, a larger source exponent improves the guaranteed $L_2$ approximation rate up to order $\lambda$, attained when the exponents $\nu_{h,j}, \nu_{q,j}$ are at least two. These bounds quantify the error from regularizing the population bridge equations. Next, to control the additional error from replacing population expectations by training-sample averages, Theorem~\ref{thm: minimax bridge rates} uses the critical-radius condition in Assumption~\ref{asm: bridge complexity}.

To quantify the sampling error, Assumption~\ref{asm: bridge complexity} uses the critical radii of the function classes in the regularized minimax bridge estimation. For a class $\mathcal A$ with a fixed envelope $L\geq1$, let $\mathcal A_L^\star=\{ca/L:a\in\mathcal A,\ |c|\leq1\}$ be its normalized symmetric star hull. Its localized Rademacher complexity at radius $r$ is
\begin{equation}
    \mathcal R_N(\mathcal A_L^\star,r)
    =\E\left[\sup_{\substack{v\in\mathcal A_L^\star\\\|v\|_2\leq r}}
      \left|\frac{1}{N}\sum_{i=1}^{N}\xi_i v(\cO_i)\right|\right],
  \label{eq: localized Rademacher complexity}
\end{equation}
where the $\xi_i$ are independent random signs, each equally likely to be $-1$ or $1$, and independent of the observations. The supremum in \eqref{eq: localized Rademacher complexity} is taken only over functions within $L_2$ distance $r$ of zero. Hence, this bound concerns the size of the signed averages within that neighborhood. A critical radius is any $r>0$ for which $\mathcal R_N(\mathcal A_L^\star,r)\leq r^2$.

In particular, Assumption~\ref{asm: bridge complexity} requires the sequence $\varepsilon_{j,n}$ in \eqref{eq: bridge critical radius} to bound the critical radii of all function classes used by the two bridge estimators. The following assumption specifies those function classes, ensures that the population ridge approximations are available for comparison, and states the accuracy required in fitting the bridges.

\begin{assumption}[Bridge estimation regularity]
    For each $j\in\{\psi,\theta\}$ and each training data fold, suppose that the following conditions hold.

    (i) The outcome $Y$ and the functions in $\cH_j$ and $\cQ_j$ are uniformly bounded by constants independent of $n$, and both function classes are deterministic, symmetric, and star-shaped about zero. At the tuning values in \eqref{eq: bridge tuning}, $h_{j,\lambda_{h,j}}\in\cH_j$ and $q_{j,\lambda_{q,j}}\in\cQ_j$.

    (ii) The common upper bound $\varepsilon_{j,n}$ in Assumption~\ref{asm: bridge complexity} applies to the critical radii of the normalized symmetric star hulls of
    \begin{equation}
        \cH_j\cF_j,\quad Y\cF_j,\quad \cF_j^2,\quad \cQ_j\cG_j,\quad \mathcal K_\delta\cG_j,\quad \cG_j^2,\quad \cH_j^2-\cH_j^2,\quad \cQ_j^2-\cQ_j^2.
      \label{eq: bridge complexity classes}
    \end{equation}
    Products, squares, and differences are pointwise. The sequence satisfies $\varepsilon_{j,n}\gtrsim\sqrt{\log(n)/n}$ with a sufficiently large constant.

    (iii) For each regularized minimax bridge estimation, the fitted value of the empirical objective is within $O_p(\varepsilon_{j,n}^2)$ of its infimum over the candidate function class.
  \label{asm: bridge estimation regularity}
\end{assumption}

The function classes in Assumption~\ref{asm: bridge estimation regularity}(ii) follow directly from the objectives in the bridge estimation~\eqref{eq: minimax h} and \eqref{eq: minimax q}. Both contain products of a bridge candidate and a test function. The outcome criterion also contains $Y$ times a test function, whereas the treatment criterion averages a test function under the stochastic policy, giving the class $\mathcal K_\delta\cG_j$. The square-difference classes arise when comparing the empirical ridge penalties at a fitted bridge and its population ridge approximation. Assumption~\ref{asm: bridge estimation regularity}(i) makes that comparison feasible, and Assumption~\ref{asm: bridge estimation regularity}(iii) bounds the contribution of numerical optimization to the resulting error.

\subsection{Proof of Theorem~\ref{thm: minimax bridge rates}}
\label{app: one-stage bridge rates}

We begin by showing the convergence rates in \eqref{eq: minimax source rates} for the regularized minimax bridge estimators. 
To simplify notation, we suppress the fold index on the fitted bridges. In \eqref{eq: minimax h}, the outcome $Y$ is observed, so its preliminary estimation error is zero. To apply the same argument to \eqref{eq: minimax q}, we examine how the stochastic policy average $\mathcal{K}_{\delta} t$ impacts both the population criterion and its empirical counterpart.

At the population level, the identity $\E[\mathcal K_\delta t]=\E[q_jt]$ in \eqref{eq: appendix adjoint identity} gives, for every $q\in\cQ_j$, $t\in\cG_j$, and the observed treatment bridge $q_j$ that satisfies \eqref{eq: observed treatment bridge}, it follows that
\begin{align*}
    \E\!\left[q(Z,A,C_j)t(W,A,C_j)-\mathcal K_\delta t(\cO)\right]
    &=\E\!\left[\{q(Z,A,C_j)-q_j(Z,A,C_j)\}t(W,A,C_j)\right]\\
    &=\left\langle T_j^*(q-q_j),t\right\rangle .
\end{align*}
Thus the expression maximized over $t$ is $2\langle T_j^*(q-q_j),t\rangle-\|t\|_2^2$. By the closedness Assumption~\ref{asm: bridge classes}, $T_j^*(q-q_j)\in\cG_j$. Completing the square gives the supremum $\|T_j^*(q-q_j)\|_2^2$, attained at $t=T_j^*(q-q_j)$. For the outcome bridge, the same calculation gives $\|T_j(h-h_j)\|_2^2$, attained at $T_j(h_j-h)$ by symmetry and closedness.

Then, it remains to control the fluctuation of the policy average $\mathcal{K}_{\delta} t$ for $t\in\cG_j$. The observed treatment bridge equation gives $r_{j,\delta}=T_j^*q_j\leq\|q_j\|_\infty$ almost surely. Hence, it follows from \eqref{eq: policy continuity} that $\|\mathcal K_\delta t\|_2 \leq \|q_j\|_\infty^{1/2}\|t\|_2$. Applying the localized concentration inequality of \citet[Lemma~C.1]{meza2025nested} to $\mathcal K_\delta\cG_j$ in \eqref{eq: bridge complexity classes} yields, with probability tending to one and uniformly over $t\in\cG_j$,
$$
    \left|(\E_n^{(-k)}-\E)\mathcal K_\delta t\right|
    \lesssim \varepsilon_{j,n}\|\mathcal K_\delta t\|_2+\varepsilon_{j,n}^2
    \lesssim \varepsilon_{j,n}\|t\|_2+\varepsilon_{j,n}^2,
$$
where the first inequality sign uses the critical radius of the transformed class, and the second inequality sign follows from Jensen's inequality to express the bound in the norm of the original test function, as required for the ridge comparison.

With this bound, the comparison argument of \citet[Theorem~1]{meza2025nested} applies to both empirical criteria. For the treatment bridge, take $\lambda=\lambda_{q,j}$ and compare $\hat q_j$ with $q_{j,\lambda}$, which is admissible by Assumption~\ref{asm: bridge estimation regularity}(i). By the normal equation for $q_{j,\lambda}$ in \eqref{eq: population ridge bridge}, the excess population ridge objective at $\hat q_j$ is the sum on the left below. Then, applying the localized bound to the moment and penalty classes in Assumption~\ref{asm: bridge estimation regularity}(ii) and allowing for the optimization error in Assumption~\ref{asm: bridge estimation regularity}(iii) gives
$$
    \|T_j^*(\hat q_j-q_{j,\lambda})\|_2^2+\lambda\|\hat q_j-q_{j,\lambda}\|_2^2
    =O_p\!\left(\varepsilon_{j,n}^2+\|T_j^*(q_{j,\lambda}-q_j)\|_2^2\right).
$$
The corresponding comparison for $\hat h_j$ uses $h_{j,\lambda}$ at $\lambda=\lambda_{h,j}$. To pass from errors relative to the ridge approximations to errors relative to the bridges, apply the population approximation bounds of \citet[Lemma~C.9]{meza2025nested} under Assumption~\ref{asm: bridge source}. The triangle inequality then gives
\begin{align*}
    \|T_j(\hat h_j-h_j)\|_2^2+\lambda_{h,j}\|\hat h_j-h_j\|_2^2
        &=O_p\!\left(\varepsilon_{j,n}^2+\lambda_{h,j}^{1+\min\{\nu_{h,j},1\}}\right),\\
    \|T_j^*(\hat q_j-q_j)\|_2^2+\lambda_{q,j}\|\hat q_j-q_j\|_2^2
        &=O_p\!\left(\varepsilon_{j,n}^2+\lambda_{q,j}^{1+\min\{\nu_{q,j},1\}}\right).
\end{align*}

The tuning rule \eqref{eq: bridge tuning} makes the regularization term in each bound of the same order as the sampling term $\varepsilon_{j,n}^2$. To see this, fix $b\in\{h,q\}$. By \eqref{eq: source rate exponents}, $1-\omega_{b,j}=1/(1+\min\{\nu_{b,j},1\})$. Then, the substitution of $\lambda_{b,j}\asymp\varepsilon_{j,n}^{2(1-\omega_{b,j})}$ gives
$$
    \lambda_{b,j}^{1+\min\{\nu_{b,j},1\}}
    \asymp
    \varepsilon_{j,n}^{2(1-\omega_{b,j})(1+\min\{\nu_{b,j},1\})}
    = \varepsilon_{j,n}^2.
$$
Each left-hand side is thus a sum of two nonnegative terms of total order $O_p(\varepsilon_{j,n}^2)$. The first term is the squared projected error, so taking square roots gives
$$
    \|T_j(\hat h_j-h_j)\|_2=O_p(\varepsilon_{j,n}),\qquad
    \|T_j^*(\hat q_j-q_j)\|_2=O_p(\varepsilon_{j,n}).
$$
The second term is the squared ordinary $L_2$ error multiplied by $\lambda_{b,j}$. Dividing by this factor and using the tuning rule $\lambda_{b,j}\asymp\varepsilon_{j,n}^{2(1-\omega_{b,j})}$ once more implies that for $b\in\{h,q\}$,
$$
    \|\hat b_j-b_j\|_2^2
    = O_p\!\left(\frac{\varepsilon_{j,n}^2}{\lambda_{b,j}}\right)
    = O_p\!\left(\varepsilon_{j,n}^{2-2(1-\omega_{b,j})}\right)
    = O_p\!\left(\varepsilon_{j,n}^{2\omega_{b,j}}\right).
$$
Taking square roots gives the ordinary $L_2$ rate $O_p(\varepsilon_{j,n}^{\omega_{b,j}})$ for each bridge, which completes the proof of \eqref{eq: minimax source rates}.

Finally, we show that condition~\eqref{eq: source exponent condition} implies the projected product-rate condition~\eqref{eq: projected rate condition}.

To apply these individual rates to Theorem~\ref{thm-DML}, recall that the bias bound in \eqref{eq: projected bias bound} pairs the projected error of one bridge with the ordinary $L_2$ error of the other. Note that the substitution of \eqref{eq: minimax source rates} gives
\begin{align*}
    \|T_j\Delta h_j\|_2\,\|\Delta q_j\|_2
      &=O_p\!\left(\varepsilon_{j,n}^{1+\omega_{q,j}}\right),\\
    \|\Delta h_j\|_2\,\|T_j^*\Delta q_j\|_2
      &=O_p\!\left(\varepsilon_{j,n}^{1+\omega_{h,j}}\right).
\end{align*}
Because \eqref{eq: projected rate condition} uses the smaller product and $\varepsilon_{j,n}\to0$, the larger of $\omega_{h,j}$ and $\omega_{q,j}$ gives the sharper bound. Hence, the minimum in \eqref{eq: projected rate condition} is $O_p(\varepsilon_{j,n}^{1+\max\{\omega_{h,j},\omega_{q,j}\}})$. By Assumption~\ref{asm: bridge complexity}, $\varepsilon_{j,n}=\widetilde O(n^{-\alpha_j})$. Then, under the strict inequality in \eqref{eq: source exponent condition} such that $\alpha_j\left [1+\max\{\omega_{h,j},\omega_{q,j}\}\right ]>\frac{1}{2}$, the left-hand side of \eqref{eq: projected rate condition} is $o_p(n^{-1/2})$ even after accounting for logarithmic factors. Therefore, this proves that the projected product-rate condition~\eqref{eq: projected rate condition} holds if \eqref{eq: source exponent condition} is satisfied.

\section{Data-generating process in Simulation studies}

In simulation studies, we consider two data-generating processes to evaluate estimation of the total, direct, and indirect effects of a stochastic treatment intervention under unmeasured confounding.

Let $U,\epsilon_X,\epsilon_Z,\epsilon_W,\epsilon_A,\epsilon_M,\epsilon_Y$ be mutually independent standard normal variables. Following the NPSEM~\eqref{eq-NPSEM}, the observed variables are generated according to
 \begin{align}
    X &= 0.5U+\sqrt{0.75}\epsilon_X, \notag \\
    Z &= 0.3X+U+0.5\epsilon_Z, \qquad W = 0.3X+U+0.5\epsilon_W, \notag \\
    A &= 0.5X+0.6U+0.3Z+\epsilon_A, \notag \\
    M &= 0.15A+0.5U+0.3X+\rho\left\{0.2\sin(A)+0.3\sin(X)\right\}+\epsilon_M, \notag \\
    Y &= 1+0.5A+0.8M+0.1A^2+0.5U+0.2(U^2-1)+0.2W+0.3X \notag \\
      &\quad +\rho\left\{0.3\sin(A)+0.2\sin(M)+0.2\sin(U)\right\}+\epsilon_Y.
  \label{eq: simulation DGP}
\end{align}
The linear setting takes $\rho=0$: the covariate, proxy, treatment, and mediator equations are linear, although the outcome equation includes quadratic terms. The nonlinear setting takes $\rho=1$ and adds sinusoidal terms to both the mediator and outcome equations. In both settings, $U$ directly affects $X$ and confounds the treatment-outcome, treatment-mediator, and mediator-outcome relationships, with $Z,W$ serving as observed proxies. The variable $U$ is regarded as unobservable and unavailable to the feasible estimators.

The stochastic intervention is specified by the Gaussian policy kernel
\begin{equation}
    K_{\delta}(\cdot|A,X)=\cN\left\{A+\delta\expit(0.5X),(0.4\delta)^2\right\}, \qquad \delta=0.5,
  \label{eq: simulation policy}
\end{equation}
where $\expit(t)=\{1+\exp(-t)\}^{-1}$ and intervention randomization for $A_{\delta}$ is independent of the generating variables.

\putbib[proximal_stochastic_intervention]
\end{bibunit}

\end{document}